\pdfoutput=1
\documentclass[11pt,letterpaper]{article}
\usepackage[margin=1in]{geometry}
\usepackage[T1]{fontenc}
\usepackage{lmodern,microtype}
\usepackage{amsmath,amssymb,amsthm,aliascnt}
\usepackage{graphicx,booktabs,tikz,needspace}
\usepackage[font=small,labelfont=bf,labelsep=period]{caption}
\usepackage[hidelinks]{hyperref}
\usepackage[capitalise,noabbrev]{cleveref}

\makeatletter
\renewcommand\paragraph{\@startsection{paragraph}{4}{\z@}%
  {-2ex \@plus -.4ex \@minus -.15ex}%
  {2pt}%
  {\normalfont\normalsize\bfseries\raggedright}}
\makeatother

\newtheorem{theorem}{Theorem}
\newaliascnt{lemma}{theorem}
\newtheorem{lemma}[lemma]{Lemma}
\aliascntresetthe{lemma}
\newaliascnt{corollary}{theorem}
\newtheorem{corollary}[corollary]{Corollary}
\aliascntresetthe{corollary}

\newcounter{procedure}
\newcommand{\Ot}{\widetilde O}
\newenvironment{procedure}[2]{%
  \par\medskip\refstepcounter{procedure}\noindent
  \label{#2}\textbf{Algorithm \theprocedure.}\enspace\textsc{#1}\par\nopagebreak\smallskip%
}{\par\medskip}
\newcommand{\AlgoInput}[1]{\noindent\textit{Input.} #1\par\nopagebreak}
\newcommand{\AlgoOutput}[1]{\noindent\textit{Output.} #1\par\nopagebreak}
\newcommand{\Otilde}{\widetilde O}
\crefname{lemma}{Lemma}{Lemmas}
\Crefname{lemma}{Lemma}{Lemmas}
\crefname{corollary}{Corollary}{Corollaries}
\Crefname{corollary}{Corollary}{Corollaries}
\crefname{procedure}{Algorithm}{Algorithms}
\Crefname{procedure}{Algorithm}{Algorithms}

\title{Output-Sensitive Quantum Convex Hulls of Unsorted Planar Points}
\author{%
  Rathish Das \qquad Hao Sun \qquad Lendy Varela\\[.35em]
  \normalsize University of Houston, Houston, TX, USA\\[.35em]
  \small\ttfamily \href{mailto:rathish@uh.edu}{rathish@uh.edu} \qquad \href{mailto:hsun33@central.uh.edu}{hsun33@central.uh.edu} \qquad \href{mailto:lvarela@cougarnet.uh.edu}{lvarela@cougarnet.uh.edu}
}
\date{}
\hypersetup{%
  pdftitle={Output-Sensitive Quantum Convex Hulls of Unsorted Planar Points},
  pdfauthor={Rathish Das, Hao Sun, Lendy Varela},
  pdfsubject={Preprint},
  pdfkeywords={convex hull, output sensitivity, quantum query complexity}
}

\begin{document}
\maketitle
\begin{abstract}
We compute the convex hull of \(n\) planar points in arbitrary
array order using \(\Otilde(\sqrt{nh})\) quantum point
queries with high probability, where \(h\) is the number of hull
vertices. The algorithm needs no estimate of \(h\). 

We also prove a lower bound that for every fixed
point set, some permutation requires \(\Omega(\sqrt{nh})\) queries
to report the hull vertices' array addresses in canonical order,
even when the point set and its geometric hull are given in advance.
\end{abstract}

\noindent\textbf{2012 ACM Subject Classification}\enspace
Theory of computation \(\to\) Computational geometry;
Theory of computation \(\to\) Quantum query complexity.

\medskip
\noindent\textbf{Keywords and phrases}\enspace
convex hull, output sensitivity, quantum query complexity


\section{Introduction}\label{sec:intro}

We study the classical planar convex hull problem in the quantum query model, where the goal is to minimize the number of point queries.
In the convex hull problem, given an array \(X\) of \(n\) distinct planar points in arbitrary
order, report the original addresses of the \(h\) vertices of
the smallest convex set containing those points. The \emph{canonical order} starts at the
lexicographically smallest vertex and proceeds counterclockwise.
For a segment, it lists the two endpoints in lexicographic
order. We count quantum point queries, each of which
loads a point by its array address and can act on a superposition
of addresses. A million points can have a
triangular hull. Can a quantum algorithm locate its three
vertices with far fewer than a million point queries, even when
their records may sit anywhere in the array?

\begin{figure}[t]
  \centering
  \includegraphics[width=.45\linewidth]{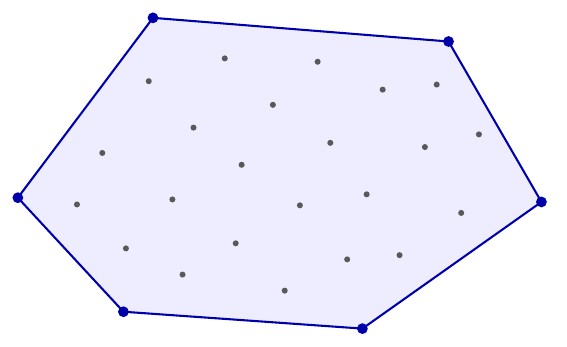}
  \caption{The shaded polygon is the convex hull of the point set.
  Its six vertices are highlighted.}
  \label{fig:convex-hull-example}
\end{figure}


Classical planar convex hull algorithms achieve \(O(n\log h)\) time
\cite{KS86,Chan}, with instance-optimal refinements
\cite{AfshaniBarbayChan} and specialized algorithms for sorted
or partially sorted inputs
\cite{GhouseGoodrich,BerkmanSchieberVishkin,GoodrichPartialHull,
HayashiNakanoOlarlu,NakanoSortedHulls,NakagawaManItoNakano}.
Table~\ref{tab:comparison} compares quantum upper bounds in point
queries. The extremal-probing and vertex-by-vertex bounds follow
from \(O(h)\) quantum extremum searches with \(O(1)\) point
queries per score evaluation. Lanzagorta and Uhlmann's
\(O(\sqrt{nh})\) time estimate for filtering assumes \(O(h)\)
survivors in expectation
\cite[Section~4.1 and Table~2]{LanzagortaUhlmannMSCS}.
On arbitrary point sets, the survivor count \(m\) can be \(\Theta(n)\)
even when \(h\) is constant. The bound for \cite{FGI} follows
from their running-time analysis with the point-loading oracle,
and \cite{FGIParallel} bounds the total number of oracle calls
in their parallel algorithm. We attain the same point-query
bound for arbitrary array order by batching bridge searches
across bands whose records can be interleaved.



\begin{table}[!ht]
\centering\small
\begin{tabular}{@{}lll@{}}
\toprule
Approach & Input order & Point-query upper bound\\
\midrule
Read all points
  & Arbitrary & \(n\)\\
Extremal probing \cite{SST}
  & Arbitrary & \(\widetilde{O}(h\sqrt n)\)\\
Vertex-by-vertex search \cite{LanzagortaUhlmannMSCS,WangZhou}
  & Arbitrary & \(\widetilde{O}(h\sqrt n)\)\\
Extreme-point filtering \cite{LanzagortaUhlmannMSCS}
  & Arbitrary & \(\widetilde{O}(\sqrt{n(m+1)})\)\\
Combine and conquer \cite{FGI}
  & Lexicographically sorted & \(\widetilde{O}(\sqrt{nh})\)\\
Parallel hull search \cite{FGIParallel}
  & Lexicographically sorted & \(\widetilde{O}(\sqrt{nh})\)\\
\textbf{This paper}
  & \textbf{Arbitrary} & \(\boldsymbol{\widetilde{O}(\sqrt{nh})}\)\\
\bottomrule
\end{tabular}
\caption{Point-query upper bounds for planar convex hulls.
Here \(n\) is the number of input points, \(h\) is the number of
hull vertices, and \(m\) is the number of points outside the hull
of the initial extreme points in the filtering method.}
\label{tab:comparison}
\end{table}


\textbf{Why arbitrary order matters. }
In a lexicographically sorted array, a vertical range of points
occupies a contiguous interval of addresses. The algorithm
of Fukuzawa, Goodrich, and Irani \cite{FGI} uses this correspondence to
search within consecutive blocks. With arbitrary input order,
points in disjoint vertical strips can alternate throughout the
array. Searching the full array separately for each of \(k\)
strips can cost \(\Otilde(k\sqrt n)\) queries.

\vspace{1em}
\textbf{Our results. }
We obtain the \(\Otilde(\sqrt{nh})\) point-query bound for
arbitrary array order and show that it is optimal up to
polylogarithmic factors for canonical address reporting.

\begin{theorem}[Unsorted planar hull]\label{thm:sequential}
Let \(X\) be an arbitrarily ordered array of \(n\ge 2\) distinct
planar points with \(h\) hull vertices, represented as in
\cref{sec:model}. For any fixed \(c>0\), with probability
at least \(1-n^{-c}\) the algorithm reports the hull vertices'
original array addresses in canonical order using
\(\Otilde(\sqrt{nh})\) point queries. It requires no
estimate of \(h\) and can also return the exact vertex
coordinates within the same query bound.
\end{theorem}

Fukuzawa, Goodrich, and Irani
\cite[Appendix~D of the arXiv version]{FGI} give an
\(\Omega(\sqrt{nh})\) query lower bound for a constructed family
of lexicographically sorted inputs. Our lower bound applies to
\textit{every fixed point set \(S\)}. Any algorithm that reports the hull
vertex addresses in canonical order with bounded error on every
permutation of \(S\) must make \(\Omega(\sqrt{nh})\) queries on
some permutation, even if it is given both \(S\) and its geometric
hull in advance. This matches our upper bound up to
polylogarithmic factors.

\begin{theorem}[Canonical hull indices under permutation]\label{thm:indices}
Fix any set \(S\) of \(n\ge 2\) distinct planar points with \(h\)
hull vertices. Any quantum algorithm that reports
the hull vertices' canonical addresses with probability at least
\(2/3\) on every permutation of \(S\) uses
\(\Omega(\sqrt{nh})\) point queries on some permutation,
even when given \(S\) and its geometric hull in advance.
\end{theorem}

\subsection{Technical overview}\label{sec:technical-overview}

\paragraph*{Batched bridge finding on an unsorted array.}
Our main algorithmic step is to find the upper-hull edge
crossing a specified cut in each of \(k\) vertical bands.
The bands are disjoint in the plane, but their records can
be interleaved throughout the input array. We adapt the
single-band slope search of Sadakane, Sugawara, and Tokuyama
\cite{SST} so that all bands can advance in one search over
the original addresses. Each band stores its own reference
point, slope bracket, and pruning rules. Two calls to
minimum by type \cite{DHHM} find the leftmost and rightmost
supporting contacts at the different trial slopes. The same
pair of calls can find a bridge in one band and narrow the
slope bracket in another.

Two progress bounds control the number of calls. Within a
reference phase, a sampled trial slope has a constant chance
of removing a constant fraction of the remaining trials or
finding the bridge. When no trial slope remains in the
bracket, each surviving point stays on the same side of the
reference's score throughout the bracket. The algorithm
records this comparison as a pruning rule, which later
searches evaluate when they read a point. A sampled reference
has a constant chance of making its phase discard a constant
fraction of the survivors or find the bridge. These two bounds
give polylogarithmically many batches for all bands together
with high probability. We use this search at each level of the
Kirkpatrick--Seidel recursion \cite{KS86}. Each active band
contains an unreported hull edge, which bounds the number
of bands per level by \(O(h)\) and gives the
\(\widetilde O(\sqrt{nh})\) point-query bound.

\paragraph*{A lower bound for every fixed geometry.}
Fix \(S\) and give the algorithm its entire geometric hull.
The remaining task is to locate the hull vertices in the
input array. Our adversary uses swaps that preserve \(S\)
while changing the required output. A query at address \(i\)
distinguishes only the swaps that touch \(i\).

When \(h\le n/2\), swapping a hull vertex with a nonvertex
gives \(h(n-h)\) neighbors per permutation. At a fixed
address, the visible swaps form a bipartite graph with
degrees \(h\) and \(n-h\) on its two sides. Its spectral
norm is their geometric mean, giving an adversary ratio
of \(\sqrt{h(n-h)}\). When \(h>n/2\), we swap two hull
vertices. Canonical order makes these swaps change the output
even when every address holds a hull vertex. Together the two
cases give an \(\Omega(\sqrt{nh})\) lower bound on some
permutation of every fixed \(S\).


\vspace{1em}
\textbf{Outline. }\Cref{sec:model} defines the point-query model and 
the quantum subroutines for finding a minimum-key record or
sampling an eligible record from each type. \Cref{sec:geometry,sec:bridges} describe the hull recursion
and bridge search, and \cref{sec:lower} gives the lower-bound proof.

\section{Point queries and searches by type}\label{sec:model}
\paragraph*{Quantum states, point queries, and coordinates.}
The basis state \(\lvert i\rangle\) represents array address \(i\).
An address register can also hold a superposition
\(\sum_i \alpha_i\lvert i\rangle\), where the complex amplitudes
satisfy \(\sum_i|\alpha_i|^2=1\). Measuring the register
returns address \(i\) with probability \(|\alpha_i|^2\). For background on quantum measurement, see~\cite{NielsenChuang}. 

For the input array \(X\), the point oracle acts as
\[
 U_X\lvert i\rangle\lvert z\rangle
   =\lvert i\rangle\lvert z\oplus\operatorname{enc}(X_i)\rangle,
\]
where \(\oplus\) denotes bitwise XOR. With an initially blank
answer register, linearity gives
\[
 U_X\left(\sum_i\alpha_i\lvert i\rangle\lvert 0\rangle\right)
   =\sum_i\alpha_i\lvert i\rangle
      \lvert\operatorname{enc}(X_i)\rangle.
\]
Thus one query associates each address component with its own
point. The loaded coordinates can be used in a reversible
computation, and applying \(U_X\) again clears the loaded point.
We count each application of \(U_X\) as one point query,
including reads at measured addresses. Computation on data
already available incurs no further point queries.


Coordinates are rational with a known bit bound. Points
may share an \(x\)-coordinate, so we use the \textbf{\textit{shear}
\(x'=x+\varepsilon y\)}. Choose \(\varepsilon>0\) small
enough that the \(y\)-term breaks ties and preserves all
strict \(x\)-comparisons. The new horizontal order is the
lexicographic order on \((x,y)\), denoted by \(\prec\).
Following the standard tie convention \cite[Sections~1.1
and~6.3]{deBergEtAl2008}, \cref{app:horizontal-order}
gives an exact choice of \(\varepsilon\) from the bit
bound, before any points are read. The shear preserves
convex combinations, orientation, and collinearity,
so an extreme vertex before the shear is still extreme.
The notation \(\Otilde\) suppresses polylogarithmic factors.
High probability means at least \(1-N^{-c}\) for any fixed
\(c>0\) on an input of size \(N\).

\paragraph*{One minimum per type.}
Each address \(i\) has a type \(g(i)\) and a key \(f(i)\).
A type is a label, and the key orders records with that label.
The goal is to return one minimum-key address for each type.
For example, given a category and a value for each record,
return the address of a least-value record in each category.
Records of the same type can occur anywhere in the array.
For either function \(F\in\{g,f\}\), the oracle acts as
\(
 U_F|i\rangle|z\rangle
   =|i\rangle|z\oplus\operatorname{enc}(F(i))\rangle .
\)

\begin{theorem}[Minimum by type {\cite[Theorem~6, arXiv version]{DHHM}}]
\label{thm:minimum-by-type}
Let \(f:[N]\to\mathbb Z_{\ge0}\) be a finite key function
and let \(g:[N]\to[k]\) be a type function that uses every
type, with \(1\le k\le N/2\). Given quantum oracle access
to \(f,g\), an algorithm uses \(O(\sqrt{Nk})\)
queries to return a minimum-key address of every type
simultaneously with probability at least \(1/2\).
\end{theorem}

\paragraph*{Evaluating a type or key from one record.}
Suppose \(F(i)=\phi(i,X_i;D)\), where \(D\) is classical
data already available when the search starts. It stays
fixed during that call and may be updated before the next one.
Load \(X_i\) with \(U_X\), compute \(\phi\) reversibly, and XOR
its value into the answer register. Reverse the evaluation of
\(\phi\) and clear \(X_i\) with \(U_X^\dagger\). This
compute--copy--uncompute construction follows Bennett
\cite{Bennett1973} and acts on a superposition without
measuring the address. Only loading and clearing \(X_i\)
cost point queries. \Cref{lem:single-record-oracles}
gives the circuit and handles known auxiliary records.
Thus \cref{thm:minimum-by-type} uses \(O(\sqrt{Nk})\)
point queries when both \(g\) and \(f\) have this form.

\begin{samepage}
\begin{lemma}[Extrema and samples by type]\label[lemma]{lem:types}
On a domain of \(N\) records and \(1\le k\le N\) requested
types, suppose type, eligibility, and keys can be evaluated
coherently with \(O(1)\) point queries. In \(O(\sqrt{Nk}\log(1/\eta))\)
point queries one can return a minimum-key eligible record
per nonempty type and an empty answer per empty type, with
error at most \(\eta\), for \(0<\eta<1/2\). At the same cost,
one can sample one eligible record per nonempty type. For a
fixed subset of \(a\) of the \(m\) eligible records of a type,
the probability that its sample lies in this subset is at
least \(a/(8m)-\eta\).
\end{lemma}
\end{samepage}

\begin{procedure}{ExtremaByType}{alg:extrema-type}
\AlgoInput{The point oracle and the caller's domain, requested
types, type and key rules \(g,f\), and error target \(\eta\).}
\AlgoOutput{A minimum-key eligible address or an empty entry per type.}
\begin{enumerate}
\item Add a sentinel for every requested type and the dummy type.
Pad with dummy records until the number of types is at most
half the domain size.
\item Run \cref{thm:minimum-by-type} on these type and key
oracles for all types, repeating independently
\(\lceil\log_2(1/\eta)\rceil\) times.
\item Verify the returned records and keep the smallest key
per type, starting from its sentinel. Drop the dummy answer
and replace each surviving sentinel by an empty entry.
\end{enumerate}
\end{procedure}

\begin{samepage}
\begin{procedure}{SampleByType}{alg:sample-type}
\AlgoInput{The point oracle, domain, types and eligibility rule
\(g\) supplied, and the error target.}
\AlgoOutput{One sampled eligible address per nonempty type;
empty answers for the other types.}
\begin{enumerate}
\item Draw a fresh priority function \(H\) using the seed
construction in \cref{sec:proof-search-types}.
\item Return answers of \textsc{ExtremaByType} with given \(g\) and key
\((H(i),i)\) for eligible records.
\end{enumerate}
\end{procedure}
\end{samepage}

We call one invocation of either procedure a \emph{batch}.
Both procedures return measured addresses. The caller may
read the corresponding points and use their coordinates to
choose the rules for the next search. \Cref{sec:geometry}
starts by using this interface to choose where to split the hull.

\subsection{Proof of the batched search lemma}
\label{sec:proof-search-types}

\begin{proof}[Proof of \cref{lem:types}]
We first give the \(k\) requested types one known sentinel
each and put every ineligible record in a dummy type with
its own sentinel. Pad the domain with dummy records, if
needed, to at least \(2(k+1)\) addresses. This costs no
input queries and gives a domain of size \(O(N)\).
Every type now occurs. Every genuine eligible record has
a better key than its sentinel. Thus a correct minimum is
a genuine answer when one exists and the sentinel otherwise.

By \cref{thm:minimum-by-type}, one execution returns all
minima with probability at least \(1/2\) in
\(O(\sqrt{Nk})\) queries to the type and key oracles. Each
such query uses \(O(1)\) point queries by hypothesis.
Each execution returns \(O(k)\) addresses. Read them,
verify their types and keys, and retain the smallest
verified key per type over the executions, including the
sentinels. Verification takes \(O(k)\) point queries per
execution, which is at most \(O(\sqrt{Nk})\).
If one execution returns all minima, this merging step
returns all minima. With
\(\lceil\log_2(1/\eta)\rceil\) independent executions the
error probability is at most \(\eta\).

\textbf{Sampling priorities. }%
Choose a power of two \(R\ge4N\) with \(R=O(N)\), and
regard the \(N\) addresses as distinct elements of the
finite field \(\mathbb F_R\). Draw \(\alpha,\beta\)
independently and uniformly in that field and set
\(H(i)=\alpha i+\beta\). Use a fixed bijection of the field
elements to \(\{0,\ldots,R-1\}\) to order their priorities.
For distinct addresses \(i,j\), specifying \(H(i)\) and
\(H(j)\) determines a unique pair \((\alpha,\beta)\).
Thus the priorities are uniform and pairwise independent.
This is the standard affine hash family
\cite{Vadhan12}. Each batch uses a fresh seed, held fixed
during its repeated minimum searches. Priorities are
computed from an address and the seed.

For a type with \(m>0\) eligible records, choose
\(T=\lfloor R/(2m)\rfloor\) for the analysis and set
\(p=T/R\). Then \(1/(4m)\le p\le1/(2m)\).
An eligible address \(i\) wins if it is the unique address
of its type with \(H(i)<T\). By a union bound and pairwise
independence, this event has probability at least
\[
  \Pr[H(i)<T]-
  \sum_{\substack{j\ne i\\j\text{ eligible for the type}}}
     \Pr[H(i)<T,\ H(j)<T]
  =p-(m-1)p^2
  \ge \frac1{8m}.
\]
The unique-winner events for distinct addresses are
disjoint. Summing over a fixed subset of size \(a\) gives
probability at least \(a/(8m)\) in an execution that finds
the exact minimum of \((H(i),i)\). The quantum search can
disagree with this exact answer with probability at most
\(\eta\), for each fixed seed. This proves the claimed
sampling guarantee. In particular, with exact minimum
answers the rank guarantee holds conditional on the data
already computed in earlier batches.
\end{proof}

\section{Constructing the planar hull}\label{sec:geometry}

\paragraph*{The main algorithm.}
We first find the leftmost and rightmost input points
$a,b$ in horizontal order. The upper chain is the sequence
of consecutive hull edges from $a$ to $b$ along the upper
boundary; the lower chain follows the lower boundary.
\textsc{PlanarHull} constructs both chains by calling
\textsc{UpperChain} twice: first with the original vertical
coordinates, then with their signs reversed while keeping the
horizontal order fixed. Joining the chains gives the hull in
canonical order. The main task is therefore to construct one
chain. To do so, \textsc{UpperChain} repeatedly asks for the
hull edges crossing selected vertical cuts, called \emph{bridges}.
We describe this recursion next and explain how to find its
bridges efficiently in \cref{sec:bridges}.

\Needspace{11\baselineskip}
\begin{procedure}{PlanarHull}{alg:planar-hull}
\AlgoInput{Point oracle $U_X$, array length $n$, known coordinate
precision, and error budget.}
\AlgoOutput{Original array addresses of the hull vertices in
canonical order, or failure.}
\begin{enumerate}
\item If $n\le1$, return the trivial hull. Otherwise find
$a,b$, the first and last points in $\prec$, using two
one-type calls to \textsc{ExtremaByType}; read their coordinates.
Report failure if an endpoint is missing or $a\not\prec b$.
\item Run $U=\textsc{UpperChain}(U_X,a,b)$ using $y$, and
$L=\textsc{UpperChain}(U_X,a,b)$ using $-y$, with the same $x'$.
Propagate any failure.
\item Return $L$ followed by the interior vertices of $U$
in reverse order, as original array addresses.
\end{enumerate}
\end{procedure}

\paragraph*{Bands and bridges.}
\textsc{UpperChain} maintains \emph{bands} whose edges have not
yet been reported. Two known upper-hull vertices $a'\prec b'$
define a band $(a',b')$: its horizontal interior is
$x'_{a'}<x'<x'_{b'}$, and its \emph{chord} is the segment $a'b'$.
The candidates are the input points in this strip strictly above
the chord. Every intermediate extreme vertex of the upper
chain must be among these candidates. A band with no candidates
has only the chord as its remaining upper-hull edge, which is
immediately reported.

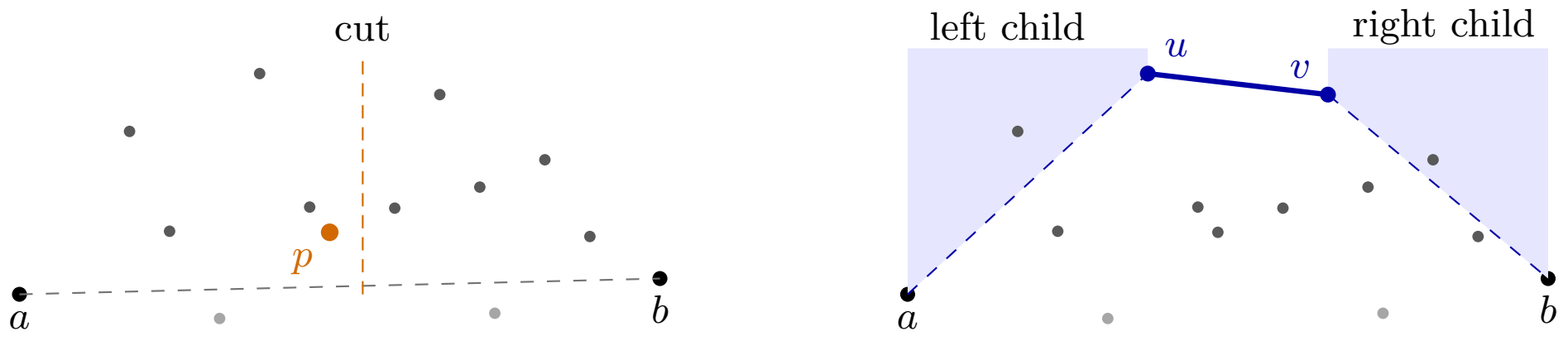
\begin{figure}[!ht]
\centering
\begin{tikzpicture}[x=.8cm,y=.84cm,every node/.style={font=\footnotesize}]
\foreach \offset in {0,7.1} {
  \begin{scope}[xshift=\offset cm]
    \foreach \x/\y in {1.1/1.55,2.4/2.1,4.2/1.9,5.25/1.28,1.5/.6,2.9/.83,3.1/.59,3.75/.82,4.6/1.02,5.7/.55}
      \fill[black!65] (\x,\y) circle (1.3pt);
    \foreach \x/\y in {2/-.23,4.75/-.18}
      \fill[black!35] (\x,\y) circle (1.3pt);
    \foreach \x/\y/\name in {0/0/a,6.4/.15/b}{
      \fill[black] (\x,\y) circle (1.7pt);
      \node[below] at (\x,\y) {\(\name\)};
    }
  \end{scope}
}
\draw[dashed,black!55] (0,0)--(6.4,.15);
\draw[densely dashed,orange!82!black] (3.43,.0)--(3.43,2.25);
\fill[orange!82!black] (3.1,.59) circle (2pt) node[below left] {\(p\)};
\node[above] at (3.43,2.25) {cut};
\begin{scope}[xshift=7.1cm]
  \fill[blue!10] (0,0)--(2.4,2.1)--(2.4,2.34)--(0,2.34)--cycle;
  \fill[blue!10] (4.2,1.9)--(6.4,.15)--(6.4,2.34)--(4.2,2.34)--cycle;
  \draw[dashed,blue!65!black] (0,0)--(2.4,2.1) (4.2,1.9)--(6.4,.15);
  \draw[very thick,blue!65!black] (2.4,2.1)--(4.2,1.9);
  \foreach \x/\y in {1.1/1.55,5.25/1.28}
    \fill[black!65] (\x,\y) circle (1.3pt);
  \fill[blue!65!black] (2.4,2.1) circle (1.8pt) node[above right] {\(u\)};
  \fill[blue!65!black] (4.2,1.9) circle (1.8pt) node[above left] {\(v\)};
  \node at (1.0,2.55) {left child};
  \node at (5.36,2.55) {right child};
\end{scope}
\end{tikzpicture}
\caption{Left, choose a point \(p\) above chord \(ab\) and
cut just after it. Right, find the crossing hull edge \(uv\).
The two subproblems search above the chords \(au\) and \(vb\)
within their horizontal ranges.}
\label{fig:bridge}
\end{figure}

The algorithm starts with the single band $(a,b)$ and processes
all active bands together at each level. In every band with
candidates, it samples one candidate $p$, called the pivot, and places a vertical
cut immediately after $p$ in horizontal order. The \emph{bridge}
$uv$ is the upper-hull edge crossing that cut, with $u\preceq
p\prec v$. Once the bridge is found, the algorithm reports $uv$
and continues with the child bands $(a',u)$ and $(v,b')$,
omitting either child whose endpoints coincide. These are the
only portions of that band's upper chain still to be found.
The next level processes all new bands in the same way; the
recursion ends when no bands remain. \Cref{fig:bridge} shows
one split.

\paragraph*{Why the bridge calls are batched.}
The input is not sorted: candidates of different bands may be
interleaved in the original array. Searching each of $k$ bands
separately could cost $\Ot(k\sqrt n)$ queries per level, which
is too expensive. Rather than construct a separate array for
each band, \textsc{SampleByType} selects one
pivot per band in a single search, and \textsc{BridgesByType}
finds the bridges for all bands with cuts in one batched call,
using $\Ot(\sqrt{nk})$ point queries. For each such band, the bridge search uses its candidates
and both known endpoints, since the bridge may be incident
to either endpoint. The membership test includes the endpoints,
even though they fail the strict candidate test. The bridge
search uses additional slope-based pruning rules of its own;
these are different from the chord test that defines candidates.
The cut alone does not reveal the bridge endpoints; finding
them is precisely the task taken up in \cref{sec:bridges}.

\begin{procedure}{UpperChain}{alg:upper-chain}
\AlgoInput{Point oracle $U_X$, known hull endpoints $a\prec b$
(with their coordinates and original addresses), choice of $y$
or $-y$, level cap and error budget.}
\AlgoOutput{The chosen chain from $a$ to $b$ as original
array addresses, or failure.}
\begin{enumerate}
\item Start with active band $(a,b)$ and an empty edge list.
\item At each level, use \textsc{SampleByType} to sample one
candidate per active band. Report the chord and close a band
whose answer is empty. In each other band, read the pivot
and place the cut immediately after it.
\item If any bands have cuts, call \textsc{BridgesByType}
once on their candidates and both original endpoints per
band. Report the returned bridges; read their endpoints
as needed and form the child bands for the next level.
\item Repeat until no bands remain. Traverse the reported
edges from $a$ to $b$; report failure if the level cap or
a subroutine fails.
\end{enumerate}
\end{procedure}

\paragraph*{Finding a point's band.}
For an original record $X_i$, the oracle determines its band
from the sorted, known left boundaries of active bands:
find the last left boundary at or before $X_i$, then check
the corresponding right boundary inclusively. Active band
intervals are disjoint even at their endpoints, since each
split leaves the reported bridge between its children.
For pivot selection the oracle requires the strict candidate
test; for bridge searches it includes candidates and endpoints.
These tests
use only $X_i$ and stored data. Thus the type and key oracles
of \cref{sec:model} can implement the batched searches with
$O(1)$ point queries per evaluation; no physical rearrangement or
scanning of the original array is needed. \Cref{alg:band-type} gives the
band membership procedure. The chord test is given in \cref{app:band-and-chord}.

\section{Finding bridges in interleaved bands}\label{sec:bridges}
\textsc{UpperChain} supplies one cut in each band with
candidates, but still needs to find the hull edge crossing
that cut. This is the task of \textsc{BridgesByType}.
For each band, the input records are its candidates and
its two known endpoints. The algorithm finds its bridge by testing
possible edge slopes and discarding records that cannot be
bridge endpoints. Because the input array is unsorted, we
perform these searches together rather than one band at a time.
The output is one ordered edge per cut, which \textsc{UpperChain}
then reports before creating the next level of bands.

\begin{lemma}[Batched bridges]\label[lemma]{lem:seqbridge}
Suppose \(N\) point records are assigned to \(k\) bands, with
a specified cut in a gap of each band's horizontal order and
at least one point on each side. If membership and cut side can
be evaluated after a point read, all ordered upper bridge endpoints
can be found in \(\Ot(\sqrt{Nk})\) point queries with high probability.
The points of each band may occur throughout the address space.
\end{lemma}

\subsection{Testing a slope}

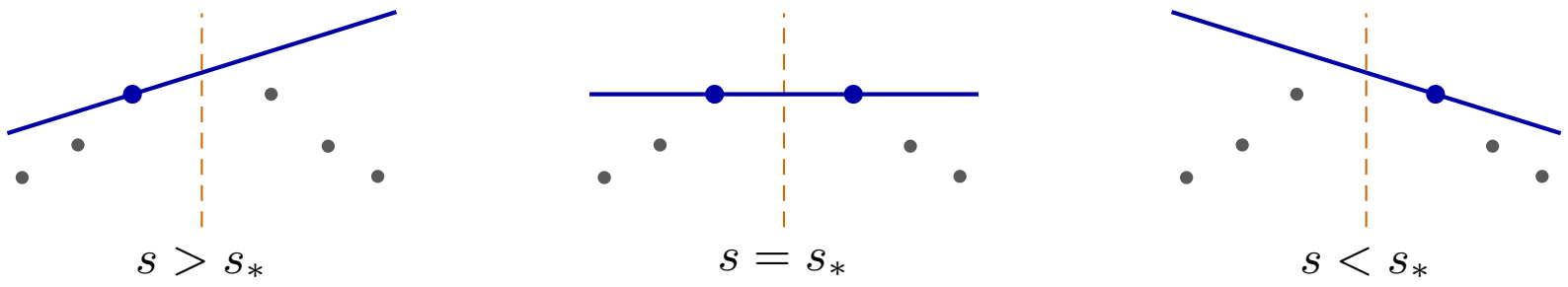
\begin{figure}[!ht]
\centering
\begin{tikzpicture}[x=.83cm,y=.81cm,every node/.style={font=\footnotesize}]
\foreach \off/\txt/\yL/\yR in {0/{\(s>s_*\)}/.7268/1.7316,3.9/{\(s=s_*\)}/1.05/1.05,7.8/{\(s<s_*\)}/1.7316/.7268}{
  \begin{scope}[xshift=\off cm]
    \draw[densely dashed,orange!82!black] (1.7,-.05)--(1.7,1.72);
    \draw[blue!65!black,thick] (.13,\yL)--(3.27,\yR);
    \foreach \x/\y in {.25/.36,.7/.63,1.14/1.05,2.26/1.05,2.72/.62,3.12/.37}
      \fill[black!65] (\x,\y) circle (1.25pt);
    \node[yshift=-2pt] at (1.7,-.26) {\txt};
  \end{scope}
}
\foreach \off/\sx in {0/1.14,3.9/1.14,3.9/2.26,7.8/2.26}{
  \begin{scope}[xshift=\off cm]
    \fill[blue!65!black] (\sx,1.05) circle (1.8pt);
  \end{scope}
}
\end{tikzpicture}
\caption{Test a slope by sliding a line down until it first touches
the points. In these three panels, the first contact is to the
left of the cut, on both sides, or to the right. Only the middle
case returns the bridge.}
\label{fig:slope}
\end{figure}

In a band, let \(uv\) be the bridge and \(s_*\) its slope.
At a trial slope \(s\), find the leftmost and rightmost
maximizers of \(L_q(s)=y_q-sx'_q\). These are the leftmost and
rightmost points touched by the supporting line of slope \(s\).
They may coincide. If they straddle the cut, their segment
is the bridge, so
return it. If both lie left of the cut, \(s>s_*\); if both
lie right, \(s<s_*\) (\cref{fig:slope}).

If \(s<s_*\), the right bridge endpoint \(v\) has a larger
score than every point \(q\) left of the cut, since
\(
 L_v(s)-L_q(s)
   =L_v(s_*)-L_q(s_*)+(s_*-s)(x'_v-x'_q)>0.
\)
The first term is nonnegative because \(v\) maximizes \(L_q(s_*)\), and the second is positive because \(s<s_*\) and \(x'_v>x'_q\). 
Hence all maximizers lie right of the cut, so \(s\) is a lower bound
on \(s_*\). Symmetrically, if \(s>s_*\), \(u\) beats every point
right of the cut: all maximizers lie left, and \(s\) is an upper
bound. At \(s=s_*\), the leftmost and rightmost maximizers are
\(u\) and \(v\). These claims hold after pruning if both bridge
endpoints survive, including with collinear contacts.

There is also an upper-envelope view. If \(c\) is the cut's
horizontal coordinate, the highest of the lines
\(s\mapsto y_q-s(x'_q-c)\) gives the height of the supporting
line at \(c\). Its minimum occurs at \(s_*\). At the minimum,
a contact on each side contributes a line of opposite slope.
This view explains why intersections of the score line of a
reference with other score lines supply candidate slopes.

\subsection{Finding a trial slope and pruning the candidates}

The bridge search repeats reference phases. In each phase, it
chooses a reference point and repeatedly tests trial slopes. If
these tests do not find the bridge, the phase ends by recording
a pruning rule, and the next phase chooses a new reference
from the remaining candidates.

Our single-band search adapts the upper-envelope method of
Sadakane, Sugawara, and Tokuyama \cite[Theorem~3.1]{SST}. A phase (or reference phase) samples a
surviving reference \(r\), meaning a point not discarded by previous
pruning rules, and starts with an open slope bracket
\(I=(s_-,s_+)=(-\infty,+\infty)\) containing \(s_*\). A trial
record is a survivor \(q\ne r\) whose segment with \(r\) has
slope \(s(r,q)\in I\). This is the \textsc{IsTrial} predicate
used below. The trial point proposes a slope; it need not be
a supporting contact or a hull vertex. Sample a trial record
and test its slope
\(s=s(r,q)\). The test either reports the bridge or determines
whether \(s<s_*\) or \(s>s_*\). In the first case, replace the
bracket by \(I=(s,s_+)\); in the second, replace it by
\(I=(s_-,s)\). Thus every unsuccessful test narrows the open
bracket while preserving \(s_*\in I\), and excludes the tested
slope and all other trials with that slope.

\begin{figure}[!ht]
\centering
\begin{tikzpicture}[every node/.style={font=\footnotesize}]
  \colorlet{bridgeleft}{blue!65!black}
  \colorlet{bridgeright}{orange!78!black}
  \colorlet{bridgeref}{violet!72!black}
  \node[font=\footnotesize\bfseries] at (2.79cm,4.16cm)
    {(a) Points and vertical cut};
  \node[font=\footnotesize\bfseries] at (9.35cm,4.16cm)
    {(b) Scores as the trial slope varies};

  \begin{scope}[xshift=.23cm,yshift=.53cm,x=.264cm,y=.238cm]
    \draw[black!58,->] (-.2,0)--(21.7,0) node[right] {\(x'\)};
    \draw[black!58,->] (0,-.15)--(0,12.8) node[above] {\(y\)};
    \foreach \x in {0,8,13,20}{
      \draw[black!52] (\x,.13)--(\x,-.13)
        node[below,inner sep=1.7pt] {\(\x\)};
    }
    \foreach \y in {5,10}{
      \draw[black!52] (.18,\y)--(-.18,\y)
        node[left,inner sep=1.5pt] {\(\y\)};
    }
    \draw[black!50,densely dashed] (10.5,0)--(10.5,11.75)
      node[above,black!75] {cut at \(x'=10.5\)};
    \draw[teal!67!black,line width=1.15pt] (8,10)--(13,10);
    \foreach \x/\y in {2/2,5/3,15/5,18/2}
      \fill[black!50] (\x,\y) circle (1.4pt);
    \fill[black!65] (0,0) circle (1.5pt) node[above right=-.7pt] {\(a\)};
    \fill[black!65] (20,0) circle (1.5pt) node[above left=-.7pt] {\(b\)};
    \fill[black!65] (3,6) circle (1.5pt) node[above=-1pt] {\(\ell\)};
    \fill[black!65] (17,6) circle (1.5pt) node[above=-1pt] {\(w\)};
    \fill[bridgeleft] (8,10) circle (1.8pt) node[above left=-.6pt] {\(u\)};
    \fill[bridgeright] (13,10) circle (1.8pt) node[above right=-.6pt] {\(v\)};
    \fill[bridgeref] (10,4) circle (1.6pt) node[below left=-.6pt] {\(p\)};
    \node[black!72,below right=-.3pt] at (15,5) {\(q_+\)};
    \node[black!72,above right=-.3pt] at (18,2) {\(q_-\)};
  \end{scope}

  \begin{scope}[xshift=9.35cm,yshift=-.15cm,x=5.86cm,y=.227cm]
    \draw[black!58,->] (-.43,3)--(.50,3);
    \draw[black!58,->] (-.43,3)--(-.43,16.95)
      node[above right=-2pt] {\(L_q(s)\)};
    \foreach \score in {5,10,15}
      \draw[black!48] (-.423,\score)--(-.437,\score)
        node[left,inner sep=1.5pt] {\(\score\)};
    \foreach \s/\name in {-.25/{-1/4},0/0,.2/{1/5}} {
      \draw[black!35,densely dashed] (\s,3)--(\s,16.25);
      \node[below,inner sep=2pt] at (\s,3) {\(\name\)};
    }
    \node[below] at (.03,1.4) {trial slope \(s\)};
    \begin{scope}
      \clip (-.424,3.02) rectangle (.405,16.4);
      \foreach \x/\y in {0/0,20/0,3/6,17/6,2/2,5/3,15/5,18/2}
        \draw[black!25] (-.42,{\y+.42*\x})--(.405,{\y-.405*\x});
      \draw[bridgeref,dashed] (-.42,8.2)--(.405,-.05);
      \draw[bridgeleft,thick] (-.42,13.36)--(.405,6.76);
      \draw[bridgeright,thick] (-.42,15.46)--(.405,4.735);
    \end{scope}
    \fill[bridgeright] (-.25,13.25) circle (1.7pt)
      node[above right=-.6pt] {\(v\)};
    \fill[teal!67!black] (0,10) circle (1.7pt)
      node[above right=-.1pt] {\(u,v\)};
    \fill[bridgeleft] (.2,8.4) circle (1.7pt)
      node[above right=-.6pt] {\(u\)};
    \node[bridgeleft,right,inner sep=1.5pt] at (.405,6.76) {\(L_u\)};
    \node[bridgeright,right,inner sep=1.5pt] at (.405,4.735) {\(L_v\)};
    \node[bridgeref,below left=-.4pt] at (-.285,6.85) {\(L_p\)};
  \end{scope}
\end{tikzpicture}
\caption{The same bridge search in point and score coordinates.
(a) The cut is at \(x'=10.5\), just after the pivot \(p\).
The segments \(pq_+\) and \(pq_-\) give the trial slopes
\(1/5\) and \(-1/4\) in the first reference phase.
(b) At slope \(s\), the largest value of \(L_q(s)=y_q-sx'_q\)
is the intercept of the upper supporting line. Dots mark
the maximizing points at the tested slopes. At \(s=0\),
the contacts \(u\) and \(v\) lie on opposite sides of the
cut, so \(uv\) is the bridge. The dashed score line is \(L_p\).}
\label{fig:worked-bridge}
\end{figure}
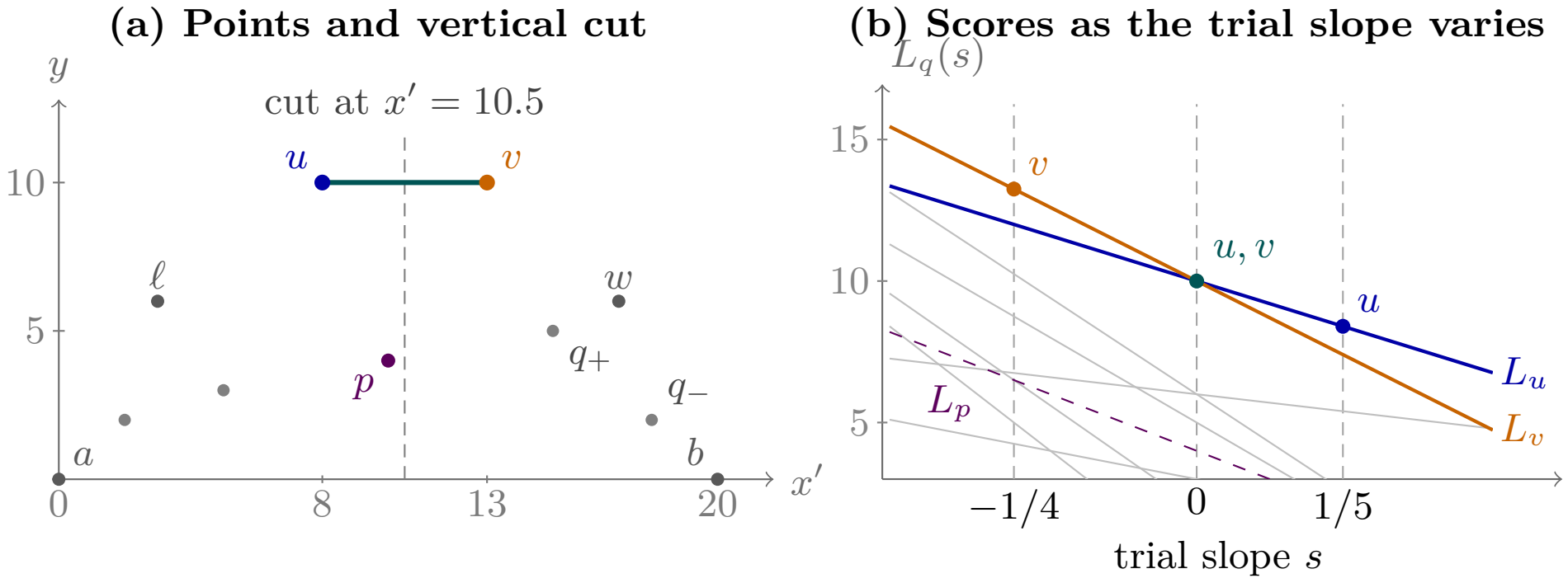

When there is no trial record left, \(s_*\) is still in \(I\).
For \(q\ne r\),
\[
 L_q(s)-L_r(s)=(x'_q-x'_r)(s(r,q)-s).
\]
Since \(s(r,q)\) is outside the open bracket, the sign of this
difference is constant on \(I\). Retain \(r\) and all survivors
that beat it on \(I\). A discarded point has smaller score than
\(r\) at \(s_*\) and cannot be a bridge endpoint. Record the
reference and bracket as one new test and start another phase.
The algorithm never needs to materialize the surviving set:
later oracle calls apply all saved rules to each queried point.
The two contacts in a slope test can differ from the trial
point, because the test considers every survivor.
\paragraph*{Tracing one reference phase.}
\Cref{fig:worked-bridge} illustrates a phase in a single band.
The cut is at \(x=10.5\), just after the pivot \(p=(10,4)\),
which is also the first reference. The trial point
\(q_+=(15,5)\) supplies \(s=1/5\). The highest score at this
slope is \(L_u(1/5)=8.4\) at \(u=(8,10)\), left of the cut.
Next \(q_-=(18,2)\) supplies \(s=-1/4\). The highest score is
\(L_v(-1/4)=13.25\) at \(v=(13,10)\), right of the cut.
The new bracket is \((-1/4,1/5)\).

Every segment from \(p\) has slope outside the open bracket.
For example, the point \((2,2)\) lies to the left of \(p\)
and its segment to \(p\) has slope \(1/4\).
Throughout the bracket its score is smaller than that of \(p\),
so the saved rule excludes it. A later phase can choose
\(u\) as reference and \(v\) as the trial point. At their
slope \(s=0\) they are the leftmost and rightmost maximizers, so the test
returns \(uv\).

\subsection{Advancing several bridge searches together}

The algorithm finds the bridges of all bands by repeatedly running
reference phases. At the beginning of each phase, it chooses a
reference point for every unresolved band. It then repeatedly
tests slopes in each band until either its bridge is found or no
trial slopes remain. In the latter case, the algorithm records a
pruning rule and processes that band again in the next reference
phase. The algorithm terminates when every band has found its
bridge.

Each band has its own reference, bracket, trial slope, and list
of pruning tests. Freeze the descriptors for one search call.
A queried point selects the proper row using its coordinates,
then uses that row to test eligibility or compute a score.
Here is one iteration.

\begin{enumerate}
\item \textbf{Choose a trial in each active band.}
\textsc{SampleByType} uses the bracket and the survivor tests
of each band. If a band has no trial, save its pruning rule and
set it aside for the rest of this reference phase.
\item \textbf{Test the slopes.} Call \textsc{ExtremaByType}
twice on the bands that returned trials. Within a band score
all its survivors using its own trial slope. Break score ties
first to the left and then to the right.
\item \textbf{Update the bands.} Use each pair of contacts to
report a bridge or narrow the corresponding bracket. Continue
until every band has either found its bridge or finished the phase.
\end{enumerate}

\begin{figure}[!ht]
\centering
\begin{tikzpicture}[
  x=.59cm,y=.26cm,
  every node/.style={font=\footnotesize},
  cut/.style={black!50,densely dashed},
  chain/.style={black!36,thick},
  test/.style={very thick},
  contact/.style={circle,draw,fill=white,minimum size=4.9pt,
                  inner sep=0pt,line width=.8pt}
]
\colorlet{bandA}{blue!69!black}
\colorlet{bandB}{orange!78!black}
\fill[blue!6] (-.43,-.54) rectangle (8.43,11.72);
\fill[orange!9] (9.57,-.54) rectangle (18.43,11.72);
\draw[cut] (4.6,-.35)--(4.6,11) (14.6,-.35)--(14.6,11);
\draw[chain] (0,0)--(2,4)--(6,4)--(8,0);
\draw[chain] (10,0)--(12,4)--(16,8)--(18,0);
\draw[bandA,densely dotted,thick] (4,1)--(6,4);
\draw[test,bandA] (0,1)--(6.6,10.9);
\draw[test,bandB] (10,2)--(18,10);
\foreach \x/\y in {0/0,4/1,6/4,8/0,10/0,14/2,18/0}
  \fill[black!70] (\x,\y) circle (1.45pt);
\node[contact,bandA] at (2,4) {};
\node[contact,bandB] at (12,4) {};
\node[contact,bandB] at (16,8) {};
\node[above left,bandA] at (2,4) {contact \(2\)};
\node[below,black!72] at (4,.86) {ref.\ \(4\)};
\node[below right,black!72] at (6,4.1) {trial \(7\)};
\node[above left,bandB] at (12,4.1) {\(6\)};
\node[above left,bandB] at (16,8.1) {\(1\)};
\node[anchor=west,bandA,font=\footnotesize\bfseries] at (.12,10.35) {Band \(A\), \(s_A=3/2\)};
\node[anchor=west,bandB,font=\footnotesize\bfseries] at (10.12,10.35) {Band \(B\), \(s_B=1\)};
\node[bandA] at (4.1,-1.65) {Lower the upper slope bound};
\node[bandB] at (14,-1.65) {Report bridge \((6,1)\)};
\end{tikzpicture}

\smallskip
\small
\begin{tabular}{@{}rcccccccccc@{}}
\toprule
Address & \textcolor{orange!78!black}{\(\mathbf{1}\)}
        & \textcolor{blue!69!black}{\(\mathbf{2}\)}
        & 3&4&5&\textcolor{orange!78!black}{\(\mathbf{6}\)}
        &7&8&9&10\\
Band & \(B\)&\(A\)&\(B\)&\(A\)&\(A\)&\(B\)&\(A\)&\(B\)&\(A\)&\(B\)\\
\(x'\) &16&2&14&4&0&12&6&10&8&18\\
\(y\) &8&4&2&1&0&4&4&0&0&0\\
\bottomrule
\end{tabular}
\caption{One batch tests a different supporting line in each
band. Rings mark the returned contacts and dashed vertical
lines mark the cuts. In \(A\), the dotted segment proposes
the slope and the supporting line touches address \(2\).
In \(B\), the line touches \(6\) and \(1\) on opposite sides.}
\label{fig:two-bands}
\end{figure}

In \cref{fig:two-bands}, the reference and trial in band \(A\)
give \(s_A=3/2\). The left contact at \((2,4)\) is the unique
maximizer, so the new upper end of its bracket is \(3/2\).
The trial in band \(B\) has \(s_B=1\). The points \((12,4)\)
and \((16,8)\) tie and straddle its cut, so that band reports
a bridge. The oracle routes addresses \(1\) and \(2\) to
different score rules in the same call. After measurement only
\(A\) continues. Its bracket update uses the contact at address
\(2\) and leaves the reference at address \(4\) unchanged. The
next sampling call has a different trial predicate for that
band. \Cref{app:bridge-execution} records the scores by address and the next
trial. The full controller is Algorithm~\ref{alg:bridges-type}.

\begin{procedure}{BridgesByType}{alg:bridges-type}
\AlgoInput{Point oracle $U_X$, bands (candidates and
original endpoints), a cut in each band, band membership rules,
error budget, and loop caps.}
\AlgoOutput{The ordered bridge endpoints for each band,
as original array addresses, or failure.}
Find the bridge in every band. The algorithm has two nested loops:
the outer loop runs reference phases, and the inner loop tests slopes
while the reference points stay fixed. Bands needing the same
operation are processed together in one batched call.
\begin{enumerate}
\item \textbf{Initialize.} Let \(G\) be the set of unresolved bands.
For each band, start with no pruning.

\item \textbf{Reference-phase loop: while \(G\ne\varnothing\), do the following.}
\begin{enumerate}
\item \textbf{Choose reference points.} Use \textsc{SampleByType}
to choose one surviving reference point \(r\) for each band
in \(G\). For each band, set its slope bracket to \((s_-,s_+)=(-\infty,+\infty)\).
Let \(A=G\) be the bands still testing slopes in this phase.

\item \textbf{Trial-slope loop: while \(A\ne\varnothing\), do the following.}
\begin{enumerate}
\item \textbf{Choose trial points.} Using \textsc{SampleByType}
with \textsc{IsTrial}, look for a surviving point \(q\ne r\)
with \(s(r,q)\in(s_-,s_+)\) in each band in \(A\).

\item \textbf{Finish phases with no trial point.}
For each band with no trial point, store its current
\((r,s_-,s_+)\) as a pruning rule. In later searches, this rule
excludes a point \(z\) if \(L_z(s)<L_r(s)\) throughout
\((s_-,s_+)\). Remove the band from \(A\), but keep it in
\(G\) because its bridge has not yet been found.

\item \textbf{Test the remaining slopes.} For every band
that received a trial point \(q\), set \(s=s(r,q)\).
Use \textsc{TestSlopesByType} to find the leftmost and rightmost maximizers,
then apply \textsc{UpdateBridge}. If it reports a bridge, save
that bridge and remove the band from both \(A\) and \(G\).
Otherwise, keep the band in \(A\) with its updated, smaller
slope bracket and test another slope in the next iteration.
\end{enumerate}

\item \textbf{Finish the reference phase.} Once \(A\) is
empty, this phase has ended for every unresolved band.
If \(G\) is still nonempty, the outer loop begins another
phase, selecting its new reference points from the survivors
of all saved pruning rules.
\end{enumerate}

\item \textbf{Return} the saved bridges when \(G\) is empty.
\end{enumerate}
\end{procedure}

\Needspace{8\baselineskip}
\begin{procedure}{BandType}{alg:band-type}
\AlgoInput{Queried original record $q$ and known active band
endpoints and labels.}
\AlgoOutput{The record's band label or the dummy type $\bot$.}
\begin{enumerate}
\item Binary-search for the last left boundary
$a_\tau\preceq q$.
If it exists and $q\preceq b_\tau$, return $\tau$;
otherwise return $\bot$.
\end{enumerate}
\end{procedure}

\begin{procedure}{TestSlopesByType}{alg:test-slopes}
\AlgoInput{The participating bands, their survivor tests and
trial slopes, point oracle, and per-search error budget.}
\AlgoOutput{The leftmost and rightmost maximizers
in every participating band, or failure.}
For each participating band, find the leftmost and rightmost
points maximizing the supporting-line score at its trial slope.
The searches in different bands are batched together.
\begin{enumerate}
\item \textbf{Define the score.} Orient the reference--trial
segment left to right and let \((d_x,d_y)\) be its coordinate
differences (so \(d_x>0\) and \(s=d_y/d_x\)). Score each
surviving point \((x',y)\) by \(d_xy-d_yx'\).
\item \textbf{Find both maximizers.} Call
\textsc{ExtremaByType} once to maximize the score with ties
broken to the left, and again with ties broken to the right.
Return the two contacts for each band.
\end{enumerate}
\end{procedure}

\begin{procedure}{UpdateBridge}{alg:update-bridge}
\AlgoInput{A band's cut after $p$, trial slope $s$,
bracket \((s_-,s_+)\), and the leftmost and rightmost maximizers $q_L,q_R$.}
\AlgoOutput{The bridge $q_Lq_R$ or an updated bracket.}
Given a trial slope \(s\) and its leftmost and rightmost
maximizers \(q_L,q_R\), either report the bridge or narrow
the current slope bracket. The cut is just after
\(p\), so \(p\) lies on its left.
\begin{enumerate}
\item \textbf{Contacts on opposite sides:} If
\(q_L\preceq p\prec q_R\), report \((q_L,q_R)\) as the bridge.
\item \textbf{Both contacts on the left:} If
\(q_R\preceq p\), replace the slope bracket by \((s_-,s)\).
\item \textbf{Both contacts on the right:} Otherwise,
replace the slope bracket by \((s,s_+)\).
\end{enumerate}
\end{procedure}

\subsection{Bridge progress and stopping rules}
\label{sec:bridge-stopping-rules}

\begin{proof}[Proof of \cref{lem:seqbridge}]
First consider an ideal execution that returns the exact
minimum for every type and seed. The slope test and the
pruning argument in \cref{sec:bridges} maintain both
bridge endpoints as survivors. The true slope \(s_*\) stays
inside the open bracket until the bridge is found.

\textbf{One reference phase. }%
Fix one band's reference. Let \(M_t\) be the number of
remaining trials after \(t\) tests, taking \(M_t=0\) after
exhaustion or success. If there are \(m\ge4\) trials,
order them by slope, breaking ties by address. The ranks
\(\lceil m/4\rceil,\ldots,\lfloor3m/4\rfloor +1 \) contain at
least \(m/2\) records. By \cref{lem:types}, a fresh seed
selects a trial in this range with probability at least
\(1/16 \). The slope update removes the chosen slope and
all slopes on one side of it. Thus it removes at least
\(m/4\) records in this event, even if some slopes tie.
If \(1\le m<4\), any tested slope removes at least one
trial. Finding the bridge sets the trial count to zero.
Consequently, conditional on the band state before a
test, the expected new trial count is at most
\(\rho m\), where \(\rho=63/64\). By iteration and
Markov's inequality, the probability that this band
still has a trial after \(t\) tests is at most \(N\rho^t\).
An extra trial call detects exhaustion after the last test.

\textbf{Across reference phases. }%
Within an unresolved band, order its \(m\ge2\) survivors
by decreasing score \(L_q(s_*)\), with address ties.
A fresh seed places the reference among the first
\(\lceil m/2\rceil\) with probability at least \(1/16\).
If another survivor ties the reference at \(s_*\), its
segment with the reference has slope \(s_*\). It stays
a trial while the bridge is unresolved. The phase
must therefore find the bridge to finish in this case.
If there is no such tie and the phase exhausts its
trials, the pruning rule keeps the reference and the
survivors with higher score at \(s_*\). A reference
among the first \(\lceil m/2\rceil\) leaves at most
\(\lceil m/2\rceil\le3m/4\) survivors. All other
reference choices leave at most \(m\).

Write \(Y_{\tau,j}\) for the survivor count of band
\(\tau\) after \(j\) phases, setting it to zero when that
bridge is found. The conditional expected count contracts
by at least the same factor \(\rho\). The initial
bands have at most \(N\) records in total. Hence
\[
 \Pr[\text{some band remains after \(j\) phases}]
 \le \mathbb E\!\left[\sum_\tau Y_{\tau,j}\right]
 \le N\rho^j .
\]
This argument uses linearity of expectation across bands.

\textbf{Caps, errors, and queries. }%
For error target \(0<\delta<1/2\), take
\[
 J_{\max}=\left\lceil
       \frac{\log(3N/\delta)}{\log(1/\rho)}\right\rceil,
 \qquad
 T_{\max}=\left\lceil
       \frac{\log(3kJ_{\max}N/\delta)}{\log(1/\rho)}\right\rceil.
\]
Allow \(J_{\max}\) phases and \(T_{\max}\) slope tests per
phase. Allow the extra trial call after the last test to
save exhausted pruning rules. If the answer requires
another slope test, report failure. By the phase bound,
the probability that the ideal process exceeds the phase
cap is at most \(\delta/3\). Condition on the state at the
start of each phase and use the trial bound. A union
bound over at most \(kJ_{\max}\) band-phase pairs gives
at most \(\delta/3\) for exceeding any trial cap.

There are at most \(B=J_{\max}(3T_{\max}+2)\) calls
to the amplified search wrappers. In one phase there is
one reference search, at most \(T_{\max}+1\) trial searches,
and two calls to the ExtremaByType function  per slope test. Give every
wrapper error target \(\eta=\delta/(3B)\).
Couple the actual and ideal processes by using the same
priority seeds. Until the first different answer, each
request has the same fixed descriptor in both processes,
so its conditional probability of disagreement is at most
\(\eta\). A union bound over the possible first errors
costs at most \(B\eta=\delta/3\). This gives total failure
probability at most \(\delta\).

Each call has at most \(k\) types on \(N\) records, and
uses \(O(\sqrt{Nk}\log(1/\eta))\) queries by
\cref{lem:types,lem:single-record-oracles}. Reading
measured references, trials, and contacts adds \(O(k)\)
queries per batch. For \(\delta\) inverse polynomial
in \(N\), both caps and \(\log(1/\eta)\) are \(O(\log N)\).
Thus the query cost is \(\Otilde(\sqrt{Nk})\).
\end{proof}

\subsection{Completing the planar-hull analysis}\label{sec:hull-analysis}
\begin{proof}[Proof of \cref{thm:sequential}]
For \(n\le1\), handle the input directly. Otherwise use
two one-type extremum calls for \(a,b\). We first analyze
the upper chain in an ideal execution with exact search
answers for the chosen seeds.

\textbf{The chain invariant. }%
At the start of each level, all active bands have disjoint
horizontal interiors. Their known endpoints lie on the
upper chain. The active bands account for all portions of
the chain whose edges have not yet been reported.

Consider a band \((a',b')\). Its chord lies in the convex
hull. Every extreme vertex of the upper chain strictly
between its endpoints lies strictly above the chord.
Indeed, an intermediate point on the chord is a convex
combination of the endpoints. Thus the candidates and
the two original endpoints contain all vertices of the chain
in the band. Their hull is contained in the original hull
and contains that chain, so the bridge search on these
records finds the original crossing edge. If there are no
candidates, the chord is the whole chain in the band.

When a bridge \(uv\) is found, the two child bands cover
exactly the remaining portions of the band. Each child
chord lies on or above the parent chord throughout its
horizontal interval. Both endpoints of the child chord
lie on or above the parent chord, and the height difference
is affine in \(x'\). Thus every child candidate was a
parent candidate. The bridge and the two child bands
preserve the chain invariant.

\textbf{Random pivots and depth. }%
If a band has \(m\) candidates and the pivot \(p\) has
horizontal rank \(j\), the bridge satisfies
\(u\preceq p\prec v\). The left child has at most
\(j-1\) candidates and the right at most \(m-j\).
For \(m\ge4\), the ranks \(\lceil m/4\rceil\) through
\(\lfloor3m/4\rfloor +1 \) contain at least \(m/2\) candidates,
and a pivot in that range leaves at most \(3m/4\) in
either child. The rank guarantee gives this event
probability at least \(1/16\) conditional on the current
bands. For \(1\le m<4\) the pivot itself always leaves
the candidate set, giving the same contraction bound.

For a fixed point \(q\), let \(X_\ell(q)\) count the
candidates in the band where \(q\) is a candidate at
level \(\ell\), or be zero if there is no such band.
By the child-candidate property, once \(q\) is no longer a candidate, it cannot become a candidate at any later level.
The preceding argument gives
\[
 \mathbb E[X_{\ell+1}(q)\mid\text{current bands}]
 \le \rho X_\ell(q),\qquad \rho=63/64 .
\]
In particular \(\mathbb E[X_\ell(q)]\le n\rho^\ell\).
Markov's inequality and a union bound over the \(n\)
points give probability at most \(n^2\rho^\ell\) of
any remaining candidate at level \(\ell\). Once no
candidate remains, one more level reports the remaining
chords.

\textbf{Number of bands and query cost. }%
Each band with a candidate has an extreme vertex in its
horizontal interior. The interiors are disjoint, so this
gives at most \(h\) such bands in a level. Each produces at
most two children. Counting even the bands whose candidate
sets are empty gives \(k=O(h)\) bands at each level.
The searchable domain has \(N=n+O(k)=O(n)\) records,
including search sentinels and padding. The pivot batch and the
bridge batch each cost \(\Otilde(\sqrt{nh})\) point queries,
by \cref{lem:types,lem:seqbridge}. Measured records require
at most \(O(k)\) further reads per level. The starting
extrema cost \(\Otilde(\sqrt n)\).

\textbf{Caps and the full hull. }%
Fix \(c>0\) and set
\[
 L=\left\lceil\frac{(c+4)\log n}{\log(1/\rho)}\right\rceil .
\]
Permit at most \(L+1\) levels per chain. The ideal
execution for either chain has a candidate at level
\(L\) with probability at most \(n^{-c-2}\).
Use \(B_{\mathrm{hull}}=2+4(L+1)\) as an upper bound
on top-level search calls, allowing two initial extrema
and at most two calls per level of each chain.
Give each such call failure budget
\(\delta=n^{-c}/(2B_{\mathrm{hull}})\).
For bridge calls use the whole-invocation budget from
\cref{sec:bridge-stopping-rules}. 
For all other search calls,  use the per-call error bound from \cref{lem:types}.

Couple the actual and ideal runs using the same seeds.
The probability of a first disagreement before the cap
is at most \(B_{\mathrm{hull}}\delta=n^{-c}/2\).
Together with the two ideal depth bounds, this gives
failure probability at most \(n^{-c}\) for \(n\ge2\).
On the complementary event the query cost is
\(\Otilde(\sqrt{nh})\), since \(L=O(\log n)\) and all
error targets are inverse polynomial in \(n\).
The caps use \(n\), and each call uses its current
band count.

Finally, reflecting \(y\) while keeping \(x'\) gives the
lower chain in the same horizontal order. Its list from
\(a\) to \(b\), followed by the interior of the upper chain
in reverse, is the canonical cyclic order. If the input is
collinear, both chains are the same segment and the list
contains just its endpoints. Original coordinates can be
read at the returned addresses using at most
\(h\le\sqrt{nh}\) further queries.
\end{proof}

\section{A lower bound for canonical hull indices}\label{sec:lower}

Even when the entire point set and its geometric hull are
known, the input permutation hides the addresses of the
vertices in canonical order. We prove that this address
recovery task needs $\Omega(\sqrt{nh})$ point queries on
some permutation of every fixed point set.

Fix a set \(S\) of \(n\ge 2\) distinct planar points with
\(h\) hull vertices. Write the hull vertices as
\(v_1,\ldots,v_h\) in canonical order. For a polygon, the
order starts at the lexicographically smallest vertex and
proceeds counterclockwise. For a segment, it lists the two
endpoints in lexicographic order.

Let \(\mathcal X\) be the set of all arrays obtained by
permuting \(S\). Write \(\operatorname{pos}_X(v)\) for the
address of point \(v\) in array \(X\). The required output is
\[
  F(X)=\bigl(\operatorname{pos}_X(v_1),\ldots,
              \operatorname{pos}_X(v_h)\bigr).
\]
The geometry fixes the order \(v_1,\ldots,v_h\) throughout
\(\mathcal X\). Their addresses depend on the permutation.

\subsection{The spectral adversary bound for hull indices}

We build a graph whose vertices are entire input arrays
and whose edges join arrays with different required outputs.
For each address \(i\), we retain the edges whose two arrays
give different answers to a point query at \(i\).

\begin{corollary}[Spectral adversary bound for planar hull indices]
\label[corollary]{cor:hull-index-adversary}
Let \(G\) be an undirected graph on \(\mathcal X\) with at
least one edge. Suppose every edge \(XY\) satisfies
\(F(X)\ne F(Y)\). Let \(\Gamma\) be the adjacency matrix of
\(G\). For each \(i\in[n]\), let \(\Gamma_i\) be the adjacency
matrix obtained by keeping only the edges \(XY\) for which
\(X_i\ne Y_i\). Then any sequential quantum algorithm that
returns \(F(X)\) with probability at least \(2/3\) on every
\(X\in\mathcal X\) makes
\[
  \Omega\!\left(
    \frac{\|\Gamma\|}{\max_{i\in[n]}\|\Gamma_i\|}
  \right)
\]
point queries on some input in \(\mathcal X\). Here
\(\|\cdot\|\) denotes the operator norm. The bound holds
even when the algorithm is given \(S\) and its geometric
convex hull in advance.
\end{corollary}

Apply the spectral adversary bound
\cite[Definition~3.3 and Theorem~1.1]{LMRSS}.
Every edge changes the output, so \(\Gamma\) is an
admissible adversary matrix. A point query at address
\(i\) reads the encoded point at that address. The
difference matrix therefore has entries
\((\Delta_i)_{XY}=\mathbf 1[X_i\ne Y_i]\). Taking the
entrywise product \(\Gamma\circ\Delta_i\) retains exactly
the edges of \(\Gamma_i\). The set \(S\) and its geometric
hull are fixed throughout the input family, so they can
be included in the algorithm's input-independent computation.

\subsection{Applying the corollary}

We use three facts about adjacency-matrix norms. An
undirected graph of maximum degree \(d\) has norm at most
\(d\) by the row-sum bound on eigenvalues. If the graph is
\(d\)-regular, the all-ones vector is an eigenvector with
eigenvalue \(d\), so its norm is exactly \(d\). Finally,
suppose a bipartite graph has constant degrees \(d_1\) and
\(d_2\) on its two sides. If its adjacency matrix is \(M\),
each row of \(M^2\) sums to \(d_1d_2\), the number of
two-step walks from the corresponding vertex. The all-ones
vector and the row-sum bound give \(\|M^2\|=d_1d_2\).
Since \(M\) is symmetric, \(\|M\|=\sqrt{d_1d_2}\).

\begin{proof}[Proof of \cref{thm:indices}]
We apply \cref{cor:hull-index-adversary} using two choices
of the graph \(G\).

\textbf{Case 1. At most half the points are hull vertices. }%
Suppose \(h\le n/2\). Join two arrays if one is obtained
from the other by swapping a hull vertex with a nonvertex.
The swap moves a hull vertex to an address that previously
held a nonvertex, changing the set of reported addresses.
Thus every edge changes the output \(F(X)\).

From any array, there are \(h\) choices for the hull vertex
and \(n-h\) choices for the nonvertex. Since the points of
\(S\) are distinct, each choice gives a different neighbor.
The full graph is \(h(n-h)\)-regular, so
\[
  \|\Gamma\|=h(n-h).
\]

Fix an address \(i\). The graph of \(\Gamma_i\) keeps
exactly the swaps involving \(i\). Partition its arrays
according to whether address \(i\) holds a hull vertex
or a nonvertex. A retained swap exchanges the kind of
point at \(i\), so every retained edge joins the two
classes. The examples in \cref{tab:address-mask} use \(i=1\).
\Cref{fig:index-adversary-sparse} describes all neighbors
in the two classes for a general address \(i\).

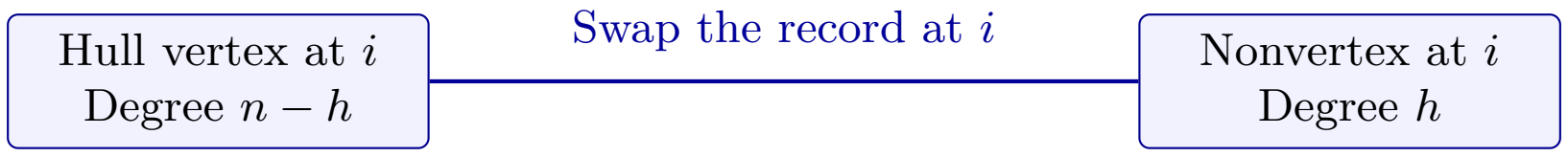
\begin{figure}[!ht]
\centering
\begin{tikzpicture}[
  every node/.style={font=\footnotesize},
  kind/.style={draw=blue!55!black,fill=blue!5,rounded corners=2pt,
               align=center,minimum width=2.9cm,minimum height=.82cm}
]
\node[kind] (vtx) at (0,0) {Hull vertex at \(i\)\\Degree \(n-h\)};
\node[kind] (nvt) at (7.8,0) {Nonvertex at \(i\)\\Degree \(h\)};
\draw[blue!60!black,thick] (vtx.east)--(nvt.west)
 node[midway,above=2pt,align=center] {Swap the record at \(i\)};
\end{tikzpicture}
\caption{The graph \(G_i\) for \(h\le n/2\). Each class
contains entire permutations. The swaps of a hull vertex
with a nonvertex that touch \(i\) always join the two classes.}
\label{fig:index-adversary-sparse}
\end{figure}

In the first class, each of the \(n-h\) nonvertices can
be swapped into \(i\). In the second, each of the \(h\)
hull vertices can be swapped into \(i\). The graph of
\(\Gamma_i\) is therefore bipartite with constant degrees
\(n-h\) and \(h\) on its two sides. Hence
\[
  \|\Gamma_i\|=\sqrt{h(n-h)}
  \qquad\text{for every }i\in[n].
\]
The adversary ratio is
\[
  \frac{\|\Gamma\|}{\max_i\|\Gamma_i\|}
    =\sqrt{h(n-h)}
    \ge \sqrt{nh/2},
\]
where the inequality uses \(n-h\ge n/2\).

\begin{table}[!ht]
\centering\small
\begin{tabular}{@{}lcccccccl@{}}
\toprule
Array & \(1\) & \(2\) & \(3\) & \(4\) & \(5\) & \(6\) & Hull indices & Swap from \(X\)\\
\midrule
\(X\) & \(v_1\) & \(z_1\) & \(v_2\) & \(z_2\) & \(v_3\) & \(z_3\) & \((1,3,5)\) & \\
\(Y\) & \(z_1\) & \(v_1\) & \(v_2\) & \(z_2\) & \(v_3\) & \(z_3\) & \((2,3,5)\) & \(1,2\)\\
\(Z\) & \(v_1\) & \(z_1\) & \(z_2\) & \(v_2\) & \(v_3\) & \(z_3\) & \((1,4,5)\) & \(3,4\)\\
\bottomrule
\end{tabular}
\caption{One address sees just some of the output-changing swaps.
The edge \(XY\) remains in \(G_1\), while \(XZ\) does not.}
\label{tab:address-mask}
\end{table}

\textbf{Case 2. More than half the points are hull vertices. }%
Suppose \(h>n/2\). Join two arrays if one is obtained from
the other by swapping two hull vertices. Suppose the swap
exchanges \(v_a\) and \(v_b\). Output slot \(a\) always
reports the address of \(v_a\), and slot \(b\) always reports
the address of \(v_b\). The swap exchanges the two distinct
addresses in those slots, changing \(F(X)\).
\Cref{fig:index-adversary-dense} illustrates this change
when every point is a hull vertex.

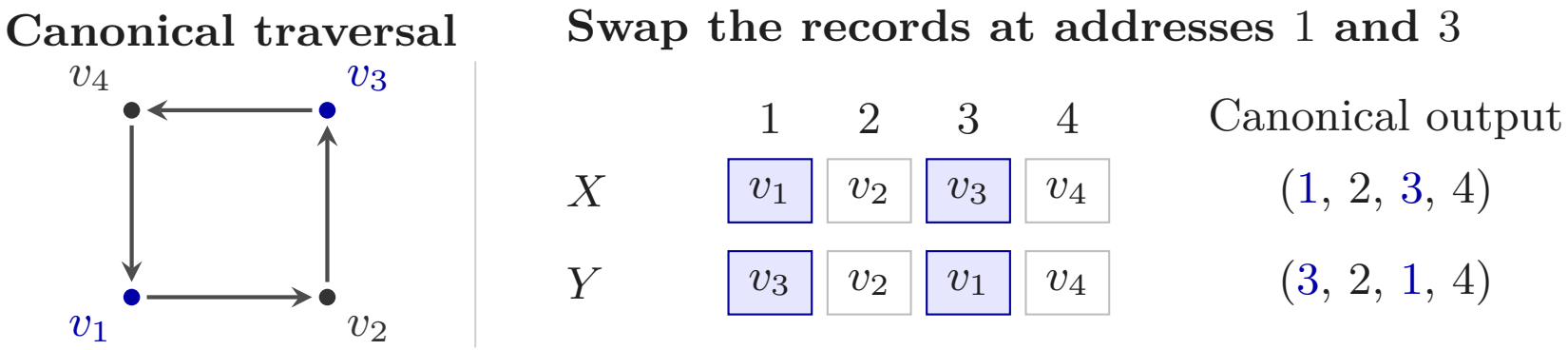
\begin{figure}[!ht]
\centering
\begin{tikzpicture}[
  x=.92cm,y=1cm,
  text=black!88,
  every node/.style={font=\footnotesize},
  cell/.style={draw=black!25,minimum width=.58cm,minimum height=.44cm,
               inner sep=0pt},
  chosen/.style={cell,fill=blue!10,draw=blue!60!black}
]
\node[font=\footnotesize\bfseries] at (1.26,0)
  {Canonical traversal};
\coordinate (v1) at (.51,-1.86);
\coordinate (v2) at (1.99,-1.86);
\coordinate (v3) at (1.99,-.56);
\coordinate (v4) at (.51,-.56);
\foreach \u/\v in {v1/v2,v2/v3,v3/v4,v4/v1} {
  \draw[-stealth,shorten <=3pt,shorten >=3pt,thick,black!70] (\u)--(\v);
}
\foreach \p/\lab/\pos/\col in {
  v1/1/below left/blue!65!black,
  v2/2/below right/black!80,
  v3/3/above right/blue!65!black,
  v4/4/above left/black!80} {
  \fill[\col] (\p) circle[radius=1.65pt]
    node[\pos,text=\col] {\(v_{\lab}\)};
}
\draw[black!18] (3.11,-.22)--(3.11,-2.21);
\node[anchor=west,font=\footnotesize\bfseries] at (3.65,0)
  {Swap the records at addresses \(1\) and \(3\)};
\foreach \j in {1,...,4} {
  \node at ({4.59+.75*\j},-.62) {\(\j\)};
}
\node at (10,-.62) {Canonical output};
\foreach \y/\name/\values in {
  -1.12/X/{v_1,v_2,v_3,v_4},
  -1.76/Y/{v_3,v_2,v_1,v_4}} {
  \node[anchor=west] at (3.65,\y) {\(\name\)};
  \foreach \v [count=\j] in \values {
    \ifodd\j
      \node[chosen] at ({4.59+.75*\j},\y) {\(\v\)};
    \else
      \node[cell] at ({4.59+.75*\j},\y) {\(\v\)};
    \fi
  }
}
\node at (10,-1.12)
  {\(({\color{blue!65!black}1},\,2,\,{\color{blue!65!black}3},\,4)\)};
\node at (10,-1.76)
  {\(({\color{blue!65!black}3},\,2,\,{\color{blue!65!black}1},\,4)\)};
\end{tikzpicture}
\caption{Case 2 (\(h>n/2\)), illustrated with \(h=n=4\).
  Output slot \(j\) gives the address of the \(j\)-th vertex
  in the canonical traversal. Swapping \(v_1\) and \(v_3\)
  exchanges their addresses in output slots \(1\) and \(3\).
  Thus \(XY\) is an edge of the adversary graph. This edge
  survives the masks at addresses \(1\) and \(3\).}
\label{fig:index-adversary-dense}
\end{figure}

There are \(\binom{h}{2}\) unordered pairs of hull
vertices. Each pair yields a distinct neighbor, so
\[
  \|\Gamma\|=\binom{h}{2}.
\]
For a fixed address \(i\), when a hull vertex occupies \(i\),
there are \(h-1\) choices of a second hull vertex to swap
into \(i\). When a nonvertex occupies \(i\), no such swap
touches \(i\). The graph of \(\Gamma_i\) therefore has
maximum degree at most \(h-1\) and
\(\|\Gamma_i\|\le h-1\). Since \(h\ge2\), we obtain
\[
  \frac{\|\Gamma\|}{\max_i\|\Gamma_i\|}
    \ge \frac{\binom{h}{2}}{h-1}
    = \frac h2
    \ge \frac{\sqrt{nh}}{2\sqrt 2},
\]
where the last inequality uses \(h>n/2\).

Both cases give an adversary ratio of
\(\Omega(\sqrt{nh})\). By \cref{cor:hull-index-adversary},
some permutation of \(S\) therefore requires
\(\Omega(\sqrt{nh})\) sequential point queries, even
when \(S\) and its geometric hull are given in advance.
\end{proof}

\newpage
\bibliographystyle{plainurl}
\bibliography{references}

@article{Bennett1973,
  author  = {Bennett, Charles H.},
  title   = {Logical Reversibility of Computation},
  journal = {IBM Journal of Research and Development},
  volume  = {17},
  number  = {6},
  pages   = {525--532},
  year    = {1973},
  doi     = {10.1147/rd.176.0525}
}

@article{Chan,
  author = {Chan, Timothy M.},
  title = {Optimal Output-Sensitive Convex Hull Algorithms in Two and Three Dimensions},
  journal = {Discrete \& Computational Geometry},
  volume = {16},
  number = {4},
  pages = {361--368},
  year = {1996}
}

@article{DHHM,
  author = {D{\"u}rr, Christoph and Heiligman, Mark and H{\o}yer, Peter and Mhalla, Mehdi},
  title = {Quantum Query Complexity of Some Graph Problems},
  journal = {SIAM Journal on Computing},
  volume = {35},
  number = {6},
  pages = {1310--1328},
  year = {2006},
  doi = {10.1137/050644719},
  url = {https://arxiv.org/abs/quant-ph/0401091}
}

@inproceedings{FGI,
  author = {Fukuzawa, Shion and Goodrich, Michael T. and Irani, Sandy},
  title = {Quantum Combine and Conquer and Its Applications to Sublinear Quantum Convex Hull and Maxima Set Construction},
  booktitle = {41st International Symposium on Computational Geometry (SoCG)},
  series = {LIPIcs},
  volume = {332},
  pages = {51:1--51:15},
  year = {2025},
  doi = {10.4230/LIPIcs.SoCG.2025.51},
  url = {https://arxiv.org/abs/2504.06376}
}

@inproceedings{LMRSS,
  author = {Lee, Troy and Mittal, Rajat and Reichardt, Ben W. and {\v S}palek, Robert and Szegedy, Mario},
  title = {Quantum Query Complexity of State Conversion},
  booktitle = {52nd IEEE Symposium on Foundations of Computer Science (FOCS)},
  pages = {344--353},
  year = {2011},
  doi = {10.1109/FOCS.2011.75}
}

@article{SST,
  author = {Sadakane, Kunihiko and Sugawara, Norito and Tokuyama, Takeshi},
  title = {Quantum Computation in Computational Geometry},
  journal = {Interdisciplinary Information Sciences},
  volume = {8},
  number = {2},
  pages = {129--136},
  year = {2002},
  doi = {10.4036/iis.2002.129}
}

@article{Vadhan12,
  author = {Vadhan, Salil P.},
  title = {Pseudorandomness},
  journal = {Foundations and Trends in Theoretical Computer Science},
  volume = {7},
  number = {1--3},
  pages = {1--336},
  year = {2012},
  doi = {10.1561/0400000010}
}

@article{KS86,
  author = {Kirkpatrick, David G. and Seidel, Raimund},
  title = {The Ultimate Planar Convex Hull Algorithm?},
  journal = {SIAM Journal on Computing},
  volume = {15},
  number = {1},
  pages = {287--299},
  year = {1986},
  doi = {10.1137/0215021}
}

@book{deBergEtAl2008,
  author = {de Berg, Mark and Cheong, Otfried and van Kreveld, Marc and Overmars, Mark},
  title = {Computational Geometry: Algorithms and Applications},
  edition = {3},
  publisher = {Springer},
  year = {2008}
}

@article{AfshaniBarbayChan,
  author = {Afshani, Peyman and Barbay, J{\'e}r{\'e}my and Chan, Timothy M.},
  title = {Instance-Optimal Geometric Algorithms},
  journal = {Journal of the ACM},
  volume = {64},
  number = {1},
  pages = {3:1--3:38},
  year = {2017},
  doi = {10.1145/3046673}
}

@inproceedings{AkmalJin,
  author = {Akmal, Shyan and Jin, Ce},
  title = {Near-Optimal Quantum Algorithms for String Problems},
  booktitle = {ACM-SIAM Symposium on Discrete Algorithms (SODA)},
  pages = {2791--2832},
  year = {2022},
  doi = {10.1137/1.9781611977073.109}
}

@misc{AllcockBaoBelovsLeeSantha,
  author = {Allcock, Jonathan and Bao, Jinge and Belovs, Aleksandrs and Lee, Troy and Santha, Miklos},
  title = {On the Quantum Time Complexity of Divide and Conquer},
  year = {2023},
  note = {arXiv:2311.16401},
  url = {https://arxiv.org/abs/2311.16401}
}

@article{AraujoParkPetruccioneSilva,
  author = {Araujo, Israel F. and Park, Daniel K. and Petruccione, Francesco and da Silva, Adenilton J.},
  title = {A Divide-and-Conquer Algorithm for Quantum State Preparation},
  journal = {Scientific Reports},
  volume = {11},
  pages = {6329},
  year = {2021}
}

@article{BerkmanSchieberVishkin,
  author = {Berkman, Omer and Schieber, Baruch and Vishkin, Uzi},
  title = {A Fast Parallel Algorithm for Finding the Convex Hull of a Sorted Point Set},
  journal = {International Journal of Computational Geometry \& Applications},
  volume = {6},
  number = {2},
  pages = {231--241},
  year = {1996},
  doi = {10.1142/S0218195996000162}
}

@misc{CameronTomeshSaleemSafro,
  author = {Ibrahim, Cameron and Tomesh, Teague and Saleem, Zain and Safro, Ilya},
  title = {Scaling Up the Quantum Divide and Conquer Algorithm for Combinatorial Optimization},
  year = {2024},
  note = {arXiv:2405.00861},
  url = {https://arxiv.org/abs/2405.00861}
}

@article{ChenSaleemPerlin,
  author = {Chen, Daniel Tzu Shiuan and Saleem, Zain Hamid and Perlin, Michael Alexandrovich},
  title = {Quantum Circuit Cutting for Classical Shadows},
  journal = {ACM Transactions on Quantum Computing},
  volume = {5},
  number = {2},
  pages = {13:1–13:21},
  year = {2024},
  doi = {10.1145/3665335}
}

@misc{ChildsKothariKovacsDeakSundaramWang,
  author = {Childs, Andrew M. and Kothari, Robin and Kovacs-Deak, Matt and Sundaram, Aarthi and Wang, Daochen},
  title = {Quantum Divide and Conquer},
  year = {2022},
  note = {arXiv:2210.06419},
  url = {https://arxiv.org/abs/2210.06419}
}

@misc{CorteseBraje,
  author = {Cortese, John A. and Braje, Timothy M.},
  title = {Loading Classical Data into a Quantum Computer},
  year = {2018},
  note = {arXiv:1803.01958},
  url = {https://arxiv.org/abs/1803.01958}
}

@misc{DurrHoyer,
  author = {D{\"u}rr, Christoph and H{\o}yer, Peter},
  title = {A Quantum Algorithm for Finding the Minimum},
  year = {1996},
  note = {arXiv:quant-ph/9607014, revised 1999},
  url = {https://arxiv.org/abs/quant-ph/9607014}
}

@inproceedings{GhouseGoodrich,
  author = {Ghouse, Mujtaba R. and Goodrich, Michael T.},
  title = {In-Place Techniques for Parallel Convex Hull Algorithms},
  booktitle = {3rd ACM Symposium on Parallel Algorithms and Architectures (SPAA)},
  pages = {192--203},
  year = {1991}
}

@article{GongDingLiWangZhou,
  author = {Gong, Li-Hua and Ding, Wei and Li, Zi and Wang, Yuan-Zhi and Zhou, Nan-Run},
  title = {Quantum \(k\)-Nearest Neighbor Classification Algorithm via a Divide-and-Conquer Strategy},
  journal = {Advanced Quantum Technologies},
  volume = {7},
  number = {6},
  pages = {2300221},
  year = {2024}
}

@article{GoodrichPartialHull,
  author = {Goodrich, Michael T.},
  title = {Constructing the Convex Hull of a Partially Sorted Set of Points},
  journal = {Computational Geometry},
  volume = {2},
  number = {5},
  pages = {267--278},
  year = {1993},
  doi = {10.1016/0925-7721(93)90023-Y}
}

@inproceedings{Grover,
  author = {Grover, Lov K.},
  title = {A Fast Quantum Mechanical Algorithm for Database Search},
  booktitle = {28th ACM Symposium on Theory of Computing (STOC)},
  pages = {212--219},
  year = {1996}
}

@misc{HarPeledRandomHulls,
  author = {Har-Peled, Sariel},
  title = {On the Expected Complexity of Random Convex Hulls},
  year = {2011},
  note = {arXiv:1111.5340},
  url = {https://arxiv.org/abs/1111.5340}
}

@article{HayashiNakanoOlarlu,
  author = {Hayashi, T. and Nakano, K. and Olariu, S.},
  title = {An \({O}((\log\log n)^2)\) Time Algorithm to Compute the Convex Hull of Sorted Points on Reconfigurable Meshes},
  journal = {IEEE Transactions on Parallel and Distributed Systems},
  volume = {9},
  number = {12},
  pages = {1167--1179},
  year = {1998},
  doi = {10.1109/71.737694}
}

@inproceedings{HoyerNeerbekShi,
  author = {H{\o}yer, Peter and Neerbek, Jan and Shi, Yaoyun},
  title = {Quantum Complexities of Ordered Searching, Sorting, and Element Distinctness},
  booktitle = {Automata, Languages and Programming (ICALP)},
  pages = {346--357},
  year = {2001},
  doi = {10.1007/3-540-48224-5_29}
}

@inproceedings{KSMaximalVectors,
  author = {Kirkpatrick, David G. and Seidel, Raimund},
  title = {Output-Size Sensitive Algorithms for Finding Maximal Vectors},
  booktitle = {1st Symposium on Computational Geometry (SoCG)},
  pages = {89--96},
  year = {1985}
}

@article{LanzagortaUhlmannMSCS,
  author = {Lanzagorta, Marco and Uhlmann, Jeffrey},
  title = {Quantum Algorithmic Methods for Computational Geometry},
  journal = {Mathematical Structures in Computer Science},
  volume = {20},
  number = {6},
  pages = {1117--1125},
  year = {2010}
}

@article{LiAlamGhosh,
  author = {Li, Junde and Alam, Mahabubul and Ghosh, Swaroop},
  title = {Large-Scale Quantum Approximate Optimization via Divide-and-Conquer},
  journal = {IEEE Transactions on Computer-Aided Design of Integrated Circuits and Systems},
  volume = {42},
  number = {6},
  pages = {1852--1860},
  year = {2023},
  doi = {10.1109/TCAD.2022.3212196}
}

@inproceedings{NakagawaManItoNakano,
  author = {Nakagawa, Masaya and Man, Duhu and Ito, Yasuaki and Nakano, Koji},
  title = {A Simple Parallel Convex Hulls Algorithm for Sorted Points and the Performance Evaluation on the Multicore Processors},
  booktitle = {International Conference on Parallel and Distributed Computing, Applications and Technologies},
  pages = {506--511},
  year = {2009},
  doi = {10.1109/PDCAT.2009.56}
}

@article{NakanoSortedHulls,
  author = {Nakano, Koji},
  title = {Computation of the Convex Hull for Sorted Points on a Reconfigurable Mesh},
  journal = {Parallel Algorithms and Applications},
  volume = {8},
  number = {3--4},
  pages = {243--250},
  year = {1996},
  doi = {10.1080/10637199608915555}
}

@book{NielsenChuang,
  author = {Nielsen, Michael A. and Chuang, Isaac L.},
  title = {Quantum Computation and Quantum Information},
  publisher = {Cambridge University Press},
  edition = {10th anniversary},
  year = {2010}
}

@book{ORourke,
  author = {O'Rourke, Joseph},
  title = {Computational Geometry in {C}},
  publisher = {Cambridge University Press},
  year = {1998}
}

@book{PreparataShamos,
  author = {Preparata, Franco P. and Shamos, Michael I.},
  title = {Computational Geometry: An Introduction},
  publisher = {Springer},
  year = {2012}
}

@article{RaynaudRandomHulls,
  author = {Raynaud, H.},
  title = {Sur l'enveloppe convexe des nuages de points al{\'e}atoires dans \(\mathbb{R}^n\). {I}},
  journal = {Journal of Applied Probability},
  volume = {7},
  number = {1},
  pages = {35--48},
  year = {1970},
  doi = {10.2307/3212146}
}

@inproceedings{SeidelLPHull,
  author = {Seidel, Raimund},
  title = {Linear Programming and Convex Hulls Made Easy},
  booktitle = {6th Symposium on Computational Geometry (SoCG)},
  pages = {211--215},
  year = {1990}
}

@incollection{SeidelHullHandbook,
  author = {Seidel, Raimund},
  title = {Convex Hull Computations},
  booktitle = {Handbook of Discrete and Computational Geometry},
  publisher = {Chapman and Hall/CRC},
  pages = {687--703},
  year = {2017}
}

@inproceedings{TomeshSaleemPerlinGokhaleSucharaMartonosi,
  author = {Tomesh, Teague and Saleem, Zain H. and Perlin, Michael A. and Gokhale, Pranav and Suchara, Martin and Martonosi, Margaret},
  title = {Divide and Conquer for Combinatorial Optimization and Distributed Quantum Computation},
  booktitle = {IEEE International Conference on Quantum Computing and Engineering (QCE)},
  volume = {1},
  pages = {1--12},
  year = {2023},
  doi = {10.1109/QCE57702.2023.00009}
}

@article{WangZhou,
  author = {Wang, Cheng and Zhou, Ri-Gui},
  title = {A Quantum Search Algorithm of Two-Dimensional Convex Hull},
  journal = {Communications in Theoretical Physics},
  volume = {73},
  number = {11},
  pages = {115102},
  year = {2021},
  doi = {10.1088/1572-9494/ac1da0}
}

@misc{WangStringRotation,
  author = {Wang, Qisheng},
  title = {A Note on Quantum Divide and Conquer for Minimal String Rotation},
  year = {2022},
  note = {arXiv:2210.09149},
  url = {https://arxiv.org/abs/2210.09149}
}

@inproceedings{FGIParallel,
  author    = {Fukuzawa, Shion and Goodrich, Michael and Irani, Sandy},
  title     = {Sublinear Work Parallel Quantum Algorithms for Computational Geometry},
  booktitle = {SOFSEM 2026: Theory and Practice of Computer Science},
  editor    = {Kozik, Jakub and Wolff, Alexander},
  series    = {Lecture Notes in Computer Science},
  volume    = {16448},
  pages     = {231--245},
  year      = {2026},
  publisher = {Springer},
  doi       = {10.1007/978-3-032-17801-5_17}
}

\section*{AI Statement}
OpenAI ChatGPT contributed to the derivation and presentation
of the canonical-index lower
bound. It also assisted in preparing the pseudocode,
mathematical exposition, and figures.
\newpage
\appendix
\section{Exact horizontal order}

\subsection{Choosing the shear parameter}
\label{app:horizontal-order}

Suppose every input coordinate is rational and can be written
as a fraction with numerator of absolute value at most
\(2^b\) and positive denominator at most \(2^b\), for a
known integer \(b\ge 0\). We choose
\[
  \varepsilon=2^{-4b-4},\qquad x'_i=x_i+\varepsilon y_i.
\]
We show that ordering the distinct input points by \(x'\)
is the same as lexicographic ordering by \((x,y)\), and that
\(x'_i\) has a finite exact representation computable from
\(X_i\) without querying any other point.

For distinct rational numbers with positive denominators
at most \(2^b\), their difference, when nonzero, has
absolute value at least \(2^{-2b}\): subtracting the two
fractions produces a nonzero integer numerator over a
denominator at most \(2^{2b}\). Since each
\(\lvert y_i\rvert\le 2^b\), for any two input points
\(p,q\) we have
\[
  \varepsilon\lvert y_p-y_q\rvert
  \le 2^{-4b-4}\,2^{b+1}
  =2^{-3b-3}<2^{-2b}.
\]
Thus, if \(x_p\ne x_q\), the perturbation
\(\varepsilon(y_p-y_q)\) is strictly smaller in
absolute value than \(x_p-x_q\), so \(x'_p-x'_q\) has
the same sign as \(x_p-x_q\). If \(x_p=x_q\), then
\(x'_p-x'_q=\varepsilon(y_p-y_q)\), which has the sign
of \(y_p-y_q\). Since the input points are distinct,
\(x'_p\ne x'_q\) for \(p\ne q\), and the order by \(x'\)
is exactly lexicographic order by \((x,y)\).

The shear \((x,y)\mapsto(x+\varepsilon y,y)\) is invertible,
with inverse \((x',y)\mapsto(x'-\varepsilon y,y)\), and
its linear part has determinant \(1\). Hence it preserves
convex combinations, hull vertices, and orientation.

Finally, \(x'_i\) can be computed exactly from the queried
point. Indeed, if \(x_i=a/c\) and \(y_i=d/e\), where
\(\lvert a\rvert,\lvert d\rvert,c,e\le 2^b\) and
\(c,e>0\), then, writing \(M=2^{4b+4}\),
\[
  x'_i=\frac{Mae+cd}{Mce}.
\]
The denominator is at most \(2^{6b+4}\), and the absolute
numerator is less than \(2^{6b+5}\). Thus \(x'_i\) has
an exact rational encoding with \(O(b+1)\) bits. Its
numerator and denominator are obtained by a fixed number
of integer additions and multiplications from the encoding
of \(X_i\) and the known value of \(M\). The parameter
\(\varepsilon\) is fixed before the first query.

\section{Eligibility predicates and their quantum implementation}
\label{app:oracle-implementation}

\begin{table}[!ht]
\centering\small
\setlength{\tabcolsep}{4pt}
\begin{tabular}{@{}p{.18\linewidth}p{.39\linewidth}cl@{}}
\toprule
Search & Eligible records & \(g(i)\) & Key \(f(i)\)\\
\midrule
First point & All input points & \(1\) & \((x'_i,i)\)\\
Last point & All input points & \(1\) & \((-x'_i,i)\)\\
Pivot & Candidates of active band \(\tau\) & \(\tau\) & \((H(i),i)\)\\
Reference & Survivors in unresolved band \(\tau\) & \(\tau\) & \((H(i),i)\)\\
Trial & Survivors in \(\tau\) passing its trial test
  & \(\tau\) & \((H(i),i)\)\\
Left contact & All survivors in \(\tau\) with a trial slope
  & \(\tau\) & \((-L_\tau(i),x'_i,i)\)\\
Right contact & Same as for the left contact
  & \(\tau\) & \((-L_\tau(i),-x'_i,i)\)\\
\bottomrule
\end{tabular}
\caption{Oracles for the seven searches on eligible records.
For ineligible records, \(g(i)=\bot\) and \(f(i)=0\).
Sampling uses the fresh priority \(H(i)\) of the batch. Keys
are minimized in lexicographic order. For a band \(\tau\) testing slope \(s_\tau\), let \(L_\tau(i)=L_{X_i}(s_\tau)=y_i-s_\tau x'_i\). Algorithm~\ref{alg:test-slopes} computes \(d_{x,\tau}L_\tau(i)\), which preserves the score order and ties in band \(\tau\).}
\label{tab:algorithm-search-keys}
\end{table}

This appendix verifies that the functions of
\cref{tab:algorithm-search-keys} fit the input oracles of
\cref{thm:minimum-by-type}. The type and key of a record
depend on its address, the loaded point, and the known data
of the current batch. The data may change after the batch
returns measured addresses.

\begin{theorem}[Reversible simulation, following Bennett \cite{Bennett1973}]
\label{thm:reversible-computation}
Let \(F\) be a function on finite bit strings computed by a
classical circuit. A reversible circuit with clean temporary
registers implements
\[
 |x\rangle|z\rangle\longmapsto |x\rangle|z\oplus F(x)\rangle
\]
and restores its temporary registers to zero.
\end{theorem}
\begin{proof}
Evaluate each gate into a fresh register while retaining its
operands, using reversible gates. Copy the answer into \(z\)
by bitwise XOR, then reverse the evaluation in reverse gate
order. The temporary registers return to zero, and \(z\)
retains the XOR. Since each step is reversible, the same
circuit acts linearly on a superposition of inputs.
\end{proof}

\begin{lemma}[Two point queries for a single-record oracle]
\label[lemma]{lem:single-record-oracles}
Fix a batch and its known data \(D\). Suppose \(F(i)\) is
computed from \(i,X_i,D\), using finite exact encodings.
Then
\[
 U_F|i\rangle|z\rangle
   = |i\rangle|z\oplus\operatorname{enc}(F(i))\rangle
\]
can be implemented with at most two sequential point queries.
\end{lemma}
\begin{proof}
Apply \(U_X\) to load \(w_i=\operatorname{enc}(X_i)\) in
a work register. Use \cref{thm:reversible-computation} to
evaluate and write \(F(i)\) into the answer register.
This computation preserves the loaded point and clears its
own temporary registers. Apply \(U_X^\dagger\) to clear the
point register. With \(W\) denoting the point register,
the sequence is
\[
\begin{aligned}
 |i\rangle|0\rangle_W|z\rangle
 &\xrightarrow{U_X}|i\rangle|w_i\rangle_W|z\rangle\\
 &\xrightarrow{\text{compute, XOR, reverse}}
   |i\rangle|w_i\rangle_W|z\oplus\operatorname{enc}(F(i))\rangle\\
 &\xrightarrow{U_X^\dagger}
   |i\rangle|0\rangle_W|z\oplus\operatorname{enc}(F(i))\rangle .
\end{aligned}
\]
For a sentinel or padding address, route the two lookups
to a fixed legal input address and use the known record
data for \(F(i)\). The
routing can be computed from \(i\) and reversed at the end.
Thus one circuit handles ordinary and known records in
superposition. Only the first and last operations query
the input array.
\end{proof}

\subsection{Band membership and the chord test}
\label{app:band-and-chord}
Active band intervals are disjoint even at their endpoints:
each bridge \(uv\), with \(u\prec v\), separates its two child
bands. Store the known band endpoints in order of left
endpoint. An input record belongs to band
\(\tau=(a_\tau,b_\tau)\) for search purposes if
\(x'_{a_\tau}\le x'_i\le x'_{b_\tau}\). To determine its band,
binary-search the left endpoints for the last one at or
before \(x'_i\), then test the corresponding right endpoint.
Thus each input address has at most one band label,
including when it is an endpoint. This is the
\textsc{BandType} procedure of \cref{alg:band-type}.

To select pivots, the type oracle also checks that the
point lies strictly above the chord. It evaluates
\[
\begin{split}
 D_\tau(i)={}&(x'_{b_\tau}-x'_{a_\tau})(y_i-y_{a_\tau})\\
 &-(y_{b_\tau}-y_{a_\tau})(x'_i-x'_{a_\tau}).
\end{split}
\]
This is the point's height above the chord, multiplied
by the positive band width. Hence \(D_\tau(i)>0\) is
the strict chord test. It involves the loaded point and
known endpoints. For the lower chain, \(y\) is the
reflected vertical coordinate.

\subsection{Survivors and trials}
\label{app:bridge-eligibility}
A bridge search includes the band's candidates and its
two original endpoints. The inclusive band test assigns
each endpoint to its band; the bridge eligibility test
keeps an interior point only if it lies strictly above the
chord. The list of saved pruning rules then describes the
survivors. All returned addresses are original input addresses.

For a saved rule \((r,s_-,s_+)\), keep \(q=r\).
If \(x'_q>x'_r\), keep \(q\) exactly when
\(s(r,q)\ge s_+\). If \(x'_q<x'_r\), keep \(q\)
exactly when \(s(r,q)\le s_-\). These tests follow from
\[
 L_q(s)-L_r(s)=(x'_q-x'_r)\bigl(s(r,q)-s\bigr).
\]
When the rule is saved, no surviving record other than
the reference has a crossing slope inside the open
bracket. Thus the sign of this score difference is fixed
throughout the bracket. A slope equal to one of its ends
is covered by the corresponding weak inequality. Testing
all saved rules uses the queried record and the stored
reference coordinates and bounds.

Trial selection then tests \(q\ne r_\tau\) and
\(s_{-,\tau}<s(r_\tau,q)<s_{+,\tau}\) for the current
reference and bracket. The circuit checks \(q\ne r_\tau\)
before forming its slope. Orient each segment so its
horizontal component is positive. Two finite slopes can
then be compared by multiplying across the denominators.
Infinite bounds use a flag. For supporting contacts, the
oracle uses the survivor test alone within each band
whose slope is being tested.

\subsection{Finite keys and coherent evaluation}
\label{app:explicit-type-and-key}
The shear in \cref{app:horizontal-order} has \(O(b+1)\)-bit
exact coordinates for the known input bit bound \(b\).
Each finite slope, determinant, and score is formed by a
fixed number of additions, multiplications, or ratios of
these coordinates. Thus there is a known bound of
\(2^{O(b+1)}\) on numerator and denominator magnitudes.
For the geometric components of a key, choose a
denominator bound \(B\). Two distinct rational quantities
with denominators at most \(B\) differ by at least \(1/B^2\).
Multiplying by a known integer greater than \(B^2\) and
rounding down preserves strict order and equality. Use a
known offset and fixed-width integer fields. Concatenating
the fields in order preserves tuple comparison.
A sentinel can reserve a leading bit to order it after
every genuine key. Priorities already have integer
encodings as in \cref{sec:proof-search-types}.

A reversible binary search saves its interval updates and
comparison bits before reversing them. Determinants and
score keys use reversible arithmetic on finite registers.
For example, if \(v\) indicates a successful band lookup
and \(c\) indicates a positive chord determinant, a
Toffoli gate maps
\[
 |v\rangle|c\rangle|0\rangle
 \longmapsto |v\rangle|c\rangle|v\land c\rangle .
\]
The last bit is the pivot-eligibility result. It controls
whether the type oracle writes the band's label or the
dummy label. The circuit then clears the bit and its
other temporary data. This is the computation in
\cref{lem:single-record-oracles}. Each rule uses just
the queried record and the fixed batch data, so every
type or key in \cref{tab:algorithm-search-keys} meets
the lemma's two conditions.

\section{A worked example of batched bridge finding}
\label{app:bridge-execution}

We trace one execution of \textsc{BridgesByType} on two
bands, \(A\) and \(B\). Their records are interleaved in the input array, as shown in
\cref{fig:two-bands}. We use the coordinates in that figure as the
\((x',y)\)-coordinates. All records in the table initially
survive. The cut is at \(x'=4.6\) in band \(A\) and at
\(x'=14.6\) in band \(B\).

\paragraph*{Start the first reference phase.}
Initially both bands are unresolved, so \(G=\{A,B\}\).
Suppose \textsc{SampleByType} returns address \(4\) as the
reference for band \(A\) and address \(6\) as the reference
for band \(B\). The caller reads these records and obtains
\(r_A=(4,1)\) and \(r_B=(12,4)\). Both bands start with
bracket \((-\infty,+\infty)\). Both references stay fixed
throughout this phase.

\paragraph*{The first batched slope test.}
Suppose the first trial-selection call returns address \(7\)
for \(A\) and address \(1\) for \(B\). In band \(A\), the
segment from \((4,1)\) to \((6,4)\) has slope \(3/2\).
In band \(B\), the segment from \((12,4)\) to \((16,8)\)
has slope \(1\). 
The algorithm uses these trial slopes in two batched calls to ExtremaByType, one to find the leftmost maximizer and the other to find the rightmost maximizer in each band.
A queried record uses the slope of its
own band.

For example, address \(1\) belongs to band \(B\), so its
score is \(8-1\cdot16=-8\). Address \(2\) belongs to band
\(A\), so its score is \(4-(3/2)\cdot2=1\). These scores
are compared within their respective bands. 
The table shows the leftmost and rightmost maximizers returned by these two batched searches.

\begin{center}
\small
\begin{tabular}{@{}c c c c@{}}
\toprule
band & Trial slope & Maximizing addresses & Result \\
\midrule
\(A\) & \(3/2\) & \(2\) & Set the upper bound to \(3/2\) \\
\(B\) & \(1\)   & \(6,1\) & Report the bridge \((6,1)\) \\
\bottomrule
\end{tabular}
\end{center}

In \(A\), both tie-breaking rules return address \(2\).
Its point lies left of the cut, so the trial slope is too
large and the bracket becomes \((-\infty,3/2)\).
The sampled trial point was address \(7\), but the supporting
contact is address \(2\). 
The corresponding call to ExtremaByType can find
address $2$ because it searches all surviving points in
the band at the chosen slope.

In \(B\), addresses \(6\) and \(1\) tie with score \(-8\).
The leftmost maximizer is at \(x'=12\) and the rightmost is
at \(x'=16\). They straddle the cut at \(x'=14.6\).
The algorithm reports their segment as the bridge and
removes \(B\) from both the current phase and the unresolved
set \(G\).

\paragraph*{Finish the first phase in band \(A\).}
band \(A\) continues with the same reference \(r_A=(4,1)\).
One possible sequence of subsequent trials is as follows.

\begin{center}
\small
\begin{tabular}{@{}c c c c@{}}
\toprule
Trial address & Trial slope & Contact address & New bracket \\
\midrule
\(2\) & \(-3/2\) & \(7\) & \((-3/2,3/2)\) \\
\(5\) & \(1/4\)   & \(2\) & \((-3/2,1/4)\) \\
\(9\) & \(-1/4\) & \(7\) & \((-1/4,1/4)\) \\
\bottomrule
\end{tabular}
\end{center}

At slopes \(-3/2\) and \(-1/4\), the unique supporting
contact is address \(7\), at \(x'=6\), to the right of the
cut. Each test raises the lower bound. At slope \(1/4\),
the unique contact is address \(2\), at \(x'=2\), to the
left of the cut. That test lowers the upper bound.

The next call to \textsc{SampleByType} returns an empty
answer. The four slopes from \(r_A\) to the other surviving
records are \(-3/2,3/2,1/4,-1/4\), so none lies in the
open bracket \((-1/4,1/4)\). The algorithm saves this
bracket and reference as a pruning rule.

To see what the rule does, consider address \(5\), at
\((0,0)\). This point is left of the reference and its
slope from the reference is \(1/4\). A point left of the
reference survives only if its slope is at most the lower
bound \(-1/4\), so address \(5\) is discarded. Similarly,
address \(9\) is right of the reference and its slope
\(-1/4\) is smaller than the upper bound \(1/4\), so it
is discarded. Addresses \(2\) and \(7\) pass the rule, and
the rule keeps the reference at address \(4\).

\paragraph*{Find the remaining bridge in the next phase.}
The only unresolved band is now \(A\). Suppose the new
reference is address \(2\), at \((2,4)\), and the next
trial is address \(7\), at \((6,4)\). Their slope is \(0\).
At slope \(0\), the score is simply the height. Addresses
\(2\) and \(7\) both have height \(4\), and the remaining
point at address \(4\) has height \(1\). The two contacts
straddle the cut, so \textsc{BridgesByType} reports the
bridge \((2,7)\). The unresolved set \(G\) is now empty.
The procedure returns \((2,7)\) for \(A\) and \((6,1)\)
for \(B\).

\section{Further related work}\label{app:related-work}

\paragraph*{Geometric hull algorithms.}
Seidel surveys convex hull algorithms and gives a
randomized approach to convex hulls and low-dimensional
linear programming \cite{SeidelHullHandbook,SeidelLPHull}.
Textbook accounts of planar hull algorithms include
\cite{deBergEtAl2008,ORourke,PreparataShamos}.
Sorted or partially sorted point sets also play a role
in parallel and sequential hull algorithms
\cite{BerkmanSchieberVishkin,GhouseGoodrich,GoodrichPartialHull,
HayashiNakanoOlarlu,NakagawaManItoNakano,NakanoSortedHulls}.
Output sensitivity occurs in the related problem of
finding maximal vectors \cite{KSMaximalVectors}.
For random inputs, the expected number of extreme points
depends on the sampling region
\cite{HarPeledRandomHulls,RaynaudRandomHulls}.

\paragraph*{Quantum input and search.}
A point-loading unitary can prepare a uniform superposition
of the input records by querying a uniform superposition of
addresses. Cortese and Braje discuss circuit constructions for
loading classical data \cite{CorteseBraje}; Nielsen and Chuang
give background on quantum registers and queries
\cite{NielsenChuang}. Grover search and quantum minimum
finding are the single-search primitives
\cite{Grover,DurrHoyer}. The minimum-by-type primitive in
this paper extends minimum finding to several labels in
one search \cite{DHHM}. H{\o}yer, Neerbek, and Shi
study quantum query bounds for ordered searching and
sorting \cite{HoyerNeerbekShi}. Our construction uses
the given input addresses throughout the recursion.

\paragraph*{Quantum divide and conquer.}
Childs, Kothari, Kovacs-Deak, Sundaram, and Wang study
quantum divide and conquer in the query model, and
Allcock, Bao, Belovs, Lee, and Santha study its time
complexity \cite{ChildsKothariKovacsDeakSundaramWang,
AllcockBaoBelovsLeeSantha}. Applications to string
problems appear in \cite{AkmalJin,WangStringRotation}.
Related uses of decomposition include state preparation
\cite{AraujoParkPetruccioneSilva}, classification
\cite{GongDingLiWangZhou}, circuit cutting \cite{ChenSaleemPerlin},
and combinatorial optimization
\cite{CameronTomeshSaleemSafro,LiAlamGhosh,
TomeshSaleemPerlinGokhaleSucharaMartonosi}.

\end{document}